\documentclass[ALICE,manyauthors]{cernphprep}
\usepackage[comma,square,numbers,sort&compress]{natbib}

\usepackage{hyperref}
\usepackage{lineno}
\usepackage{xspace}
\usepackage{graphicx}
\usepackage{dcolumn}% Align table columns on decimal point
\usepackage{bm}% bold math
\usepackage{multirow}
\usepackage{multicol}
\usepackage{booktabs}
\usepackage{tabularx}

\usepackage[T1]{fontenc}
\usepackage{orcidlink}

\newcolumntype{Y}{>{\centering\arraybackslash}X}
\newcommand{\pbpb}{\ensuremath{\text{Pb--Pb}}\xspace}
\newcommand{\ppb}{\ensuremath{\text{p--Pb}}\xspace}
\newcommand{\pp}{\ensuremath{\text{pp}}\xspace}
\newcommand{\tev}{\ensuremath{{\rm TeV}}\xspace}
\newcommand{\gevcV}{\ensuremath{{\rm GeV}/c}\xspace}

\newcommand\fig[1]{Fig.~\ref{fig:#1}\xspace}
\newcommand\pion{\ensuremath{\pi}\xspace}
\newcommand\kaon{\ensuremath{\textrm{K}}\xspace}
\newcommand\pr{\ensuremath{\textrm{p}}\xspace}
\newcommand\dEdx{\ensuremath{\td E/\td x}\xspace}

\newcommand\mean[1]{\ensuremath{\langle#1\rangle}\xspace}
\newcommand\pT{\ensuremath{p_{\textrm{T}}}\xspace}
\newcommand\mpT{\mean{\pT}}

\newcommand\td{\ensuremath{\textrm{d}}}
\newcommand\dNps[2]{\ensuremath{\td^{#1}N_{#2}}\xspace}
\newcommand\dEta{\ensuremath{\textrm{d}\eta}\xspace}
\newcommand\dNchdEta{\ensuremath{\dNps{}{\textrm{ch}}/\dEta}\xspace}
\newcommand\mdNde{\mean{\dNchdEta}}
\newcommand\cme[1]{\ensuremath{\sqrt{s}\ =\ #1\ \textrm{TeV}}}
\newcommand\cmenn[1]{\ensuremath{\sqrt{s_{\rm NN}}\ =\ #1\ \textrm{TeV}}}

\newcommand\dNdy{\ensuremath{\dNps{}{}/\td y}\xspace}
\newcommand\mdNdy{\mean{\dNdy}}

\newcommand{\pip}          {\ensuremath{\pi^{+}}}
\newcommand{\pim}          {\ensuremath{\pi^{-}}}
\newcommand{\pipm}          {\ensuremath{\pi^{\pm}}}
\newcommand{\kap}          {\ensuremath{\mathrm{K}^{+}}}
\newcommand{\kam}          {\ensuremath{\mathrm{K}^{-}}\xspace}
\newcommand{\kapm}          {\ensuremath{\mathrm{K}^{\pm}}}
\newcommand{\p}               {$\rm p$}
\newcommand{\pbar}         {$\rm\overline{p}$\xspace}

\newcommand{\eq}[1]{Eq.~(\ref{#1})\xspace}

\begin{document}%
%\linenumbers

%%%%%%%%%%%%%%%  Title page %%%%%%%%%%%%%%%%%%%%%%%%
\begin{titlepage}
% the dates below correspond to CERN approval
% please don't touch: EB chairs will take care
\PHyear{2026}       % required, will be obtained from CERN
\PHnumber{190}      % required, will be obtained from CERN
\PHdate{29 June}  % required, will be obtained from CERN
%%%%%%%%%%%%%%%%%%%%%%%%%%%%%%%%%%%%%%%%%%%%%%%%%%%%

%%% Put your own title + short title here:
\title{Multiplicity-dependent production of \pipm, \kapm, and p (\pbar) in pp collisions at $\mathbf{\sqrt{s} = 13.6}$~TeV}
\ShortTitle{\pipm, \kapm, and p (\pbar) in pp collisions at $\sqrt{s} = 13.6$~TeV}   % appears on right page headers

%%% Do not change the next lines
\Collaboration{ALICE Collaboration\thanks{See Appendix~\ref{app:collab} for the list of collaboration members}}
\ShortAuthor{ALICE Collaboration} % appears on right page headers, do not change

\begin{abstract}
In this paper, the ALICE Collaboration reports the measurement of the production of \pipm, \kapm, and p (\pbar) in proton--proton collisions at center-of-mass energy of 13.6 \tev as a function of event multiplicity, using the upgraded ALICE detector and the new data processing framework. The transverse momentum (\pT) distributions are measured at midrapidity ($|y| < 0.3$) down to 0.2 and up to 4 \gevcV. The shape of the \pT distributions and the \pT-differential particle ratios show multiplicity-dependent modifications. At high multiplicity, the \pT distributions of all measured particle species exhibit a mass-dependent hardening, a characteristic of radial flow. The average transverse momentum and ratios of \pT-integrated hadron yields to pion yields in \pp collisions remain consistent across different center-of-mass energies when compared at similar multiplicities. These trends are also consistent with observations in larger collision systems like \ppb or \pbpb. These results are compared to state-of-the-art model calculations, providing additional insights into the mechanisms of particle production in small collision systems.

\end{abstract}

\end{titlepage}

\setcounter{page}{2} %please do not remove this line

%%%%%%%%%%%%%%%%%%%%%%%%%%%%%%%%
% begin main text
%%%%%%%%%%%%%%%%%%%%%%%%%%%%%%%%

\section{Introduction}
Collisions of heavy ions at the Relativistic Heavy Ion Collider (RHIC) at BNL and the Large Hadron Collider (LHC) at CERN allow us to study the properties and evolution of the quark–gluon plasma (QGP), a phase of matter where quarks and gluons, liberated from hadronic confinement, form a strongly interacting, nearly-perfect fluid. The formation of this medium is characterized by distinct experimental signatures. These include chemical modifications, such as an increased production of strange and multi-strange hadrons~\cite {abelev2014multi,PhysRevC.78.034918,ALICE:2022wpn}, as well as collective kinematic phenomena driven by the hydrodynamic expansion of the system. This collective flow manifests as a long-range double-ridge structure in two-particle angular correlations~\cite{aamodt2012harmonic,PhysRevC.106.044906}, a hardening of hadron \pT distributions, and connects to a characteristic enhancement of \pT-dependent baryon-to-meson ratios~\cite{PhysRevLett.109.252301,PhysRevC.69.024904} as a function of event multiplicity. Recent investigations indicate that similar patterns are observed in smaller systems, such as high-multiplicity proton-proton (\pp)~\cite{Acharya:2018orn,ALICE:2020nkc,ALICE:2017jyt,Aad:2015gqa} and proton-lead (\ppb)~\cite{Adam:2015vsf,CMS:2012qk,Adam:2016bvp} collisions. These findings suggest that both QGP-like chemical equilibration and collective fluid dynamics are not unique to heavy-ion environments alone. Moreover, a progressive increase in the ratios of identified light-flavor hadron yields to pion yields has been observed across collision systems, ranging from low-multiplicity pp collisions to p–Pb and high multiplicity Pb–Pb collisions, when these ratios are plotted against the charged-particle multiplicity density at midrapidity (\dNchdEta)~\cite{Acharya:2018orn, ALICE:2017jyt, Aad:2015gqa}. These observations across the collision system size suggest a common mechanism of particle production affecting the chemical composition of the particles in the final state. 

Following the Long Shutdown 2 (LS2, [2018-2021]) of the LHC, the ALICE detector underwent a major upgrade~\cite{ALICE:2023udb}, including upgrades to its core subdetectors and the implementation of a new event processing framework.
These upgrades enable continuous readout and a significant increase in the data-taking rate. As a result, the integrated luminosity collected in pp collisions during Run 3 has increased substantially compared with previous LHC runs, reaching about $158.1~\mathrm{pb}^{-1}$ as of 2025, which exceeds the total accumulated pp collisions during Runs 1 [2009-2013] and 2 [2015-2018] combined. However, only a subset of this dataset, corresponding to an integrated luminosity of approximately $0.15~\mathrm{pb}^{-1}$, which is approximately~80 times larger than the Run~2 pp collision dataset at \cme{13}~\cite{ALICE:2020nkc}, is used for this study. This increase in dataset size translates directly to the statistical precision of the results reported here. For example, at \pT $~\approx$ 4~\gevcV in the highest multiplicity class, the pion distributions exhibit an approximately 16-fold reduction in statistical uncertainty. Moreover, the larger dataset enabled the study to be restricted to a narrower rapidity selection, improving the particle identification performance, and, consequently, the measurement systematic uncertainty for protons \pT-distributions, reducing it from approximately 9.7\% at \(\pT \approx 3~\gevcV\) in Run 2~\cite{ALICE:2020nkc} to about 6.1\% in Run 3.

This paper reports the multiplicity dependence of primary \pipm, \kapm, and \pr (\pbar) production with the upgraded ALICE experiment in pp collisions at \cme{13.6}, the highest centre-of-mass energy achieved at the LHC. The measured yields refer to primary particles only, $i.e.$, particles produced directly in a beam-beam collision or promptly as decay products of particles with $\tau < 1\ {\rm cm/c}$ originating themselves from the collision~\cite{ALICE-PUBLIC-2017-005}. The structure of this paper is as follows: Sec.~\ref{exp_setup} describes the upgraded ALICE detector, the signal extraction techniques, corrections, and the evaluation of systematic uncertainties. Sec.~\ref{results} presents the results and comparisons with various Monte Carlo (MC) model predictions with different particle production mechanisms. Finally, Sec.~\ref{sum} summarizes the key findings.

\section{Data set and experimental setup}
\label{exp_setup}
This study utilizes \pp collision data at \cme{13.6}, collected in 2024 during LHC Run 3 with the upgraded ALICE detector. One of the most notable upgrades is the replacement of the Inner Tracking System (ITS) with the new ITS2, composed of seven layers of ALPIDE monolithic active pixel sensors (MAPS)~\cite{AGLIERIRINELLA2017583}. Compared with the Run 2 ITS, the ITS2 is placed closer to the interaction point, it is lighter and achieves a spatial resolution of about $5~\mu\mathrm{m}\times5~\mu\mathrm{m}$ in $(r\varphi,z)$ coordinates, compared with $12~\mu\mathrm{m}\times100~\mu\mathrm{m}$ for the previous ITS. These three factors collectively result in an enhanced tracking resolution and a better determination of the primary vertex. The Time Projection Chamber (TPC), a key detector for tracking and particle identification, was upgraded for Run 3 by replacing its multiwire proportional chambers with Gas Electron Multiplier (GEM)-based readout chambers. This replacement drastically reduces ion backflow and space charge effects, thereby enabling continuous readout while preserving high tracking precision~\cite{ALICE:2023udb}. The TPC serves as the primary tracking detector, providing three-dimensional reconstruction of charged-particle trajectories in the pseudorapidity range $|\eta|<0.9$. It also provides particle identification through measurements of specific ionization energy loss (\dEdx). The Time-of-Flight (TOF) detector enables particle identification at intermediate \pT by measuring particle arrival times with an intrinsic resolution of approximately of 80 ps~\cite{ALICE:2025tba}. The detector covers the pseudorapidity range $|\eta|<0.9$ and efficiently separates \pion/\kaon and \kaon/\pr up to \pT $\approx$ 3 and 4 \gevcV, respectively. Additionally, the TOF detector provides accurate track timing information, which is essential for pileup rejection. The readout of the central barrel detectors was upgraded to support continuous readout~\cite{Antonioli:2013ppp}. Furthermore, the Fast Interaction Trigger (FIT) system was introduced in Run 3 to provide precise event selection and timing for the continuous readout. The FIT system replaces the V0 and T0 detector systems used during Run 2 and includes the FT0 detector, consisting of two Cherenkov counter arrays, FT0A and FT0C, covering the pseudorapidity intervals $3.5 < \eta < 4.9$ and $-3.3 < \eta < -2.1$, respectively~\cite{ALICE:2023udb}. The Run~3 detector upgrades, particularly the new ITS2 and the GEM-based TPC readout, primarily improve the vertexing precision and data acquisition capability, while maintaining similar particle identification performance to Run~2. The continuous readout allows for data-taking rates of up to $1~\mathrm{MHz}$ in pp collisions, representing an improvement of approximately two orders of magnitude compared with the Run~2 setup, which was limited to about $10~\mathrm{kHz}$~\cite{ALICE:2023udb}.

\subsection{Event selection and normalization}
In this study, a total of $\approx$ 11.5 billion minimum-bias (MB) pp events were analyzed. The collisions were selected using an MB trigger requiring signals in both FT0A and FT0C detectors in coincidence to a bunch crossing time provided by the LHC.
Data are recorded in time frames, typically of about 3ms for pp collisions, during which all relevant detectors, including the ITS, TPC, and TOF, record data continuously. 
Events occurring at the boundaries of a time frame may be only partially recorded, as some detector signals can fall outside the readout window, leading to incomplete track or vertex reconstruction. Such events are discarded due to non-uniform tracking and vertexing performance. Besides these selections, only events with a primary vertex position ($z_{\textrm{vtx}}$) reconstructed within a $|z_{\textrm{vtx}}| < 10$~cm area around the nominal interaction point along the beam axis are accepted. This analysis focuses on the INEL$>$0 event class, defined as all inelastic \pp collisions that produce at least one charged particle within the pseudorapidity range $|\eta| < 1$. Events are categorized into multiplicity classes based on detector-level percentile ranges of the FT0M forward multiplicity estimator, which is defined as the sum of signal amplitudes from both the FT0A and FT0C detectors. For each class, the mean charged-particle multiplicity density \mdNde is measured at midrapidity $(|\eta|<0.5)$; these values are summarized in Table~\ref{tab:mdNdeTable}. The value of \mdNde for the FT0M multiplicity classes used in Run~3 is found to differ from the V0M (combined amplitudes of the V0A and V0C detectors) multiplicity classes used in Run~2, as FT0 has different acceptance and reconstruction efficiency compared with the V0 detector~\cite{alicecollaboration2026inclusivemultiplicitydependentpseudorapiditydensities}.

%%%%%%%%%%%%%%%%%%%%%%%%%%% Updated table %%%%%%%%%%%%%%%%%%%%%%%%%%%%%
\begin{table*}[!hbt]
  \begin{center}
  \caption{\mdNde with total uncertainty measured in different FT0M event multiplicity classes within $|\eta|<0.5$~\cite{alicecollaboration2026inclusivemultiplicitydependentpseudorapiditydensities}. The FT0M percentile ranges correspond directly to those shown in the legends of the \pT spectra figures. Multiplicity classes are selected based on the visible inelastic scattering cross section, INEL$>0$.}
  \label{tab:mdNdeTable}
  \begin{tabular}{l c c c c c}
    \toprule
    FT0M mult. class & I & II & III & IV & V \\
    Percentile (\%) & 0--1 & 1--5 & 5--10 & 10--15 & 15--20 \\
    INEL>0 (\%) & 0–0.89 & 0.89–4.42 & 4.42–8.83 & 8.83–13.24& 13.24–17.66 \\
    \mdNde  & $21.13\pm0.37$ & $18.03\pm0.26$ & $15.44\pm0.21$ & $13.65\pm0.19$ & $12.29\pm0.17$  \\ 
    \midrule
    FT0M mult. class & VI & VII & VIII & IX & X \\
    Percentile (\%) & 20--30 & 30--40 & 40--50 & 50--70 & 70--100 \\
    INEL>0 (\%) & 17.66–26.52 & 26.52–35.46 & 35.46–44.50 & 44.50–63.27& 63.27–100 \\
    \mdNde  & $10.68\pm0.15$ & $8.93\pm0.13$ & $7.48\pm0.11$ & $5.68\pm0.09$ & $3.29\pm0.06$ \\  
    \midrule
     FT0M mult. class & XI &  &  &  & \\
    Percentile (\%) & 0--100& & & & \\
     INEL>0 (\%) & 0–100 &  & & & \\
    \mdNde  & $7.10\pm0.20$ &  &  & &  \\
    
    \bottomrule
  \end{tabular}
  \end{center}
\end{table*}

\subsection{Identification of charged pions, kaons and protons}
Two independent PID techniques, based on signals 
from the TPC and TOF detectors, are employed to measure the \pT distributions of \pip+~\pim, \kap+~\kam, and \pr+~\pbar. The \pT distributions are measured within the rapidity interval $|y| < 0.3$. This narrower window is chosen instead of the previously used $|y| < 0.5$ ~\cite{Acharya:2018orn,ALICE:2020nkc} to maximize \pion/\kaon/\pr separation power. While this reduces the raw yield, it minimizes PID systematic uncertainties without affecting the normalized \pT-differential yields. The \pT ranges in which the different PID techniques are applied for each particle species are summarized in Table~\ref{tab:PIDptpikp}. For the common \pT regions of TPC
and TOF measurements, the combined yields are obtained using a weighted average of the individual yields, with weights determined by the combined statistical and systematic uncertainties. At LHC energies near midrapidity, particle and antiparticle yields are nearly equal~\cite{Abbas:2013rua}; therefore, \pion, \kaon, and \pr denote the summed yields (\pip+~\pim, \kap+~\kam, and \pr+~\pbar) unless specified otherwise.
\begin{table}[!h]
    \centering
    \caption{Transverse momentum intervals for \pipm, \kapm, and \pr(\pbar) identification using the TPC and TOF detectors. The analysis is performed within the rapidity range $|y| < 0.3$.}
    \label{tab:PIDptpikp}
    \begin{tabular}{l c c c}
    \toprule
    \multirow{2}{*}{PID technique} & \multicolumn{3}{c}{\pT ranges (\gevcV)} \\
                                   & \pipm & \kapm & \p\ (\pbar) \\
    \midrule
    TPC & 0.2$-$0.6 & 0.3$-$0.6 & 0.3$-$0.8 \\ 
    TOF & 0.5$-$4.0 & 0.5$-$3.0 & 0.7$-$4.0 \\ 
    \bottomrule
    \end{tabular}
\end{table}
\begin{figure}[!ht]
        \begin{center}
        \includegraphics[width=.45\textwidth]{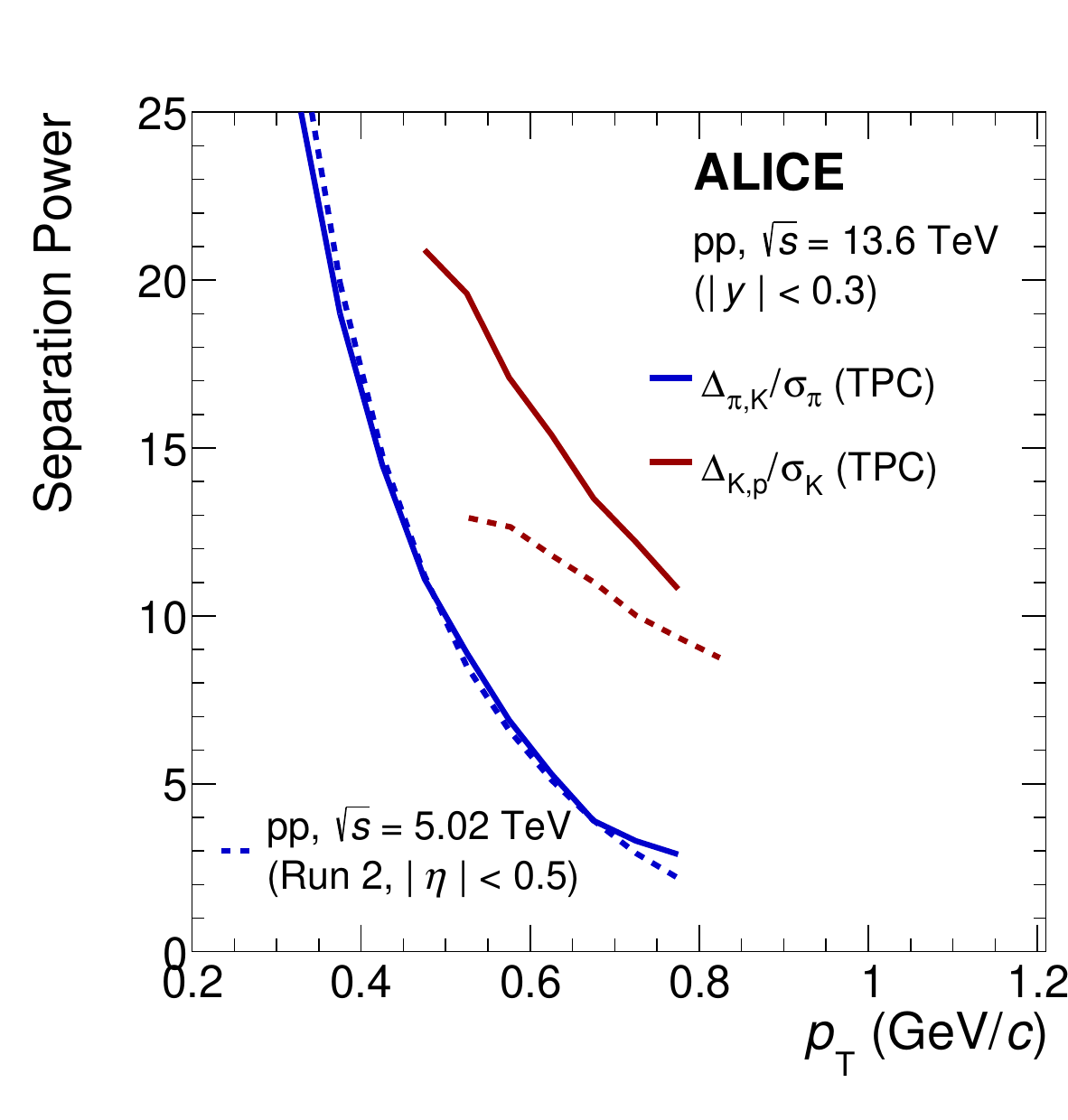}
        \includegraphics[width=.45\textwidth]{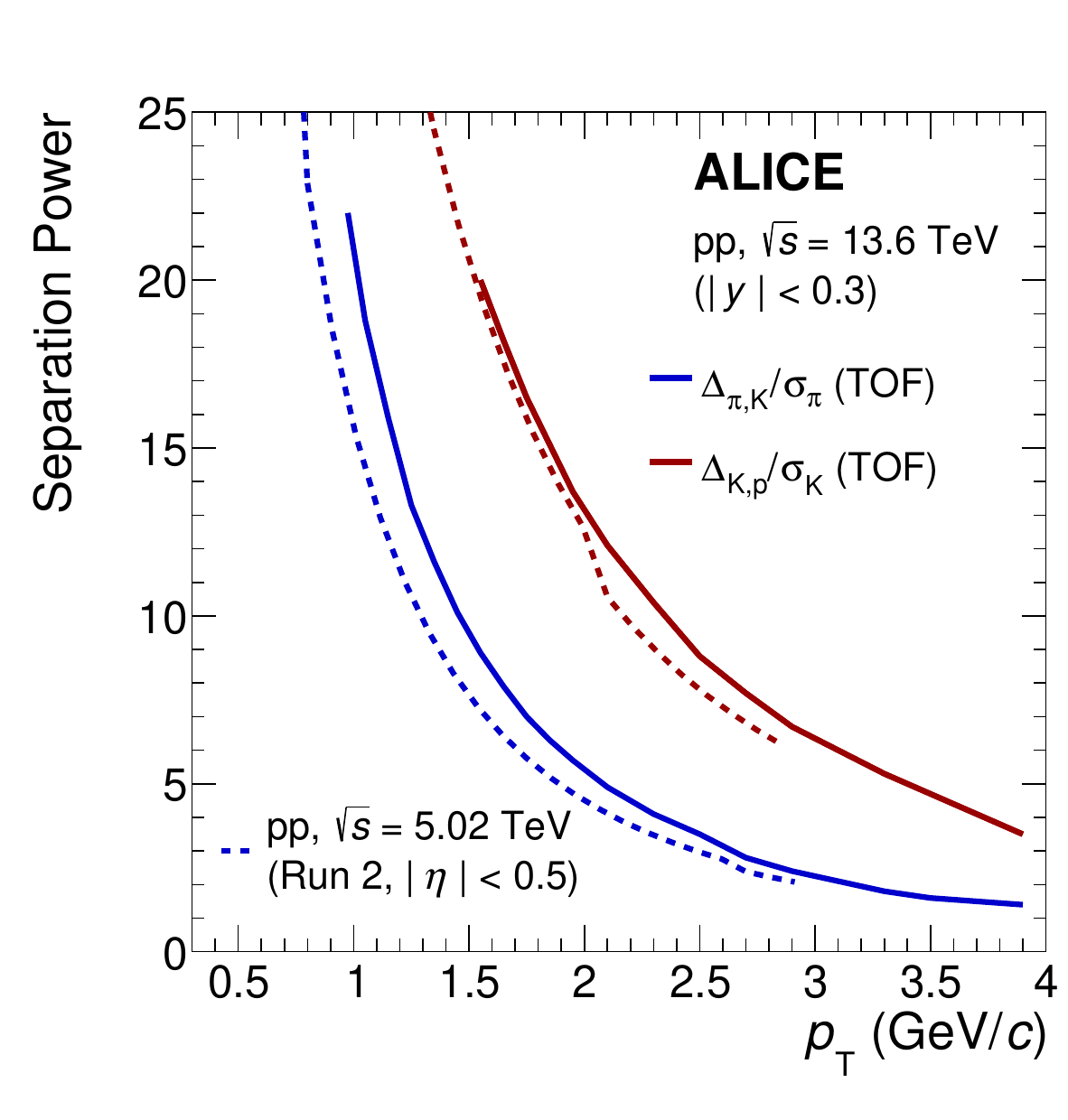}
         \caption{Separation power of hadron identification in the TPC (left) and TOF (right) as a function of \pT at midrapidity ($|y| < 0.3$) for inelastic pp collisions at \cme{13.6} (solid lines) and at ($|\eta| < 0.5$)  for  pp collisions at \cme{5.02} (dashed lines)~\cite{Acharya:2019yoi}.}
        \label{fig:separtation}
        \end{center}
\end{figure}

Particle identification is performed using the number-of-sigma variable,
\begin{equation}
N_{\sigma,i} (\pT) = \frac{\text{signal} (\pT) - \langle \text{signal} \rangle_i(\pT)}{\sigma_i(\pT)} \,,
\label{eq:nsigma_general}
\end{equation}

where $i$ denotes the particle species ($i$ = \pion, \kaon, \pr), “signal (\pT)” represents the detector-specific PID observable (such as \dEdx for TPC and measured time-of-flight for TOF), $\langle \text{signal} \rangle_i (\pT)$ is the expected mean signal for species $i$, and $\sigma_i (\pT)$ is the corresponding detector resolution. This analysis employs the standard signal extraction techniques as described in Refs.~\cite{Acharya:2018orn,Acharya:2019yoi,ALICE:2020nkc}. The left panel of \fig{separtation} shows the \pT dependence of the \pion--\kaon and \kaon--\pr separation power in the TPC, defined as the difference between the mean detector responses ($\Delta_{i,j}$(\pT)) of two particle species in units of the TPC resolution~\cite{Acharya:2019yoi} given by Eq.~\ref{eq:separation_power}. 

\begin{equation}
\label{eq:separation_power}
\textit{Sep}_{(i,j)} (\pT) = \frac{\Delta_{i,j}(\pT)}{\sigma_{i}(\pT)} = \frac{\left| \langle\text{signal}\rangle_{i}(\pT) - \langle\text{signal}\rangle_{j}(\pT) \right|}{\sigma_{i}(\pT)};
\end{equation}

This performance is shown for the current Run~3 data in \pp collisions at \cme{13.6} using the upgraded detectors (solid line), and is compared with previous Run~2 \pp collisions at \cme{5.02} (dashed line)~\cite{Acharya:2019yoi}. The large separation power at low \pT enables particle identification on a track-by-track basis using the TPC specific energy loss. For a fixed \pT interval, the resulting \(N_{\sigma,i}^{\mathrm{TPC}}\) distribution is approximately Gaussian. In momentum regions where the \dEdx bands are well separated, the particle yield is extracted using a single-Gaussian fit. At higher \pT, where contributions from multiple species overlap, multi-Gaussian fits are employed, and the yield of the particle of interest is obtained by integrating the corresponding signal component.

At intermediate \pT, where the TPC separation power decreases as compared to lower \pT, particle identification relies on tracks matched to the TOF detector. For particle identification with TOF, as mentioned above, the measured time of flight is used to calculate $N_{\sigma,i}$ in \eq{eq:nsigma_general}, which is compared with the expected value for each mass hypothesis~\cite{Acharya:2018orn}. The resulting \(N_{\sigma,i}^{\mathrm{TOF}}\) distributions serve to extract particle yields. The \pion--\kaon and \kaon--\pr separation power achieved with the TOF as a function of \pT is shown in the right panel of \fig{separtation}. For each \pT interval, the raw yield is obtained by fitting the \(N_{\sigma,i}^{\mathrm{TOF}}\) distribution as explained in Ref.~\cite{ALICE:2025tba}.

\subsection{Corrections}
To obtain the \pT-dependent distributions, the raw yield of each particle species must be corrected by several factors. The \pT-dependent distributions as a function of multiplicity are normalized to the total number of events in each multiplicity class, and the numbers are corrected for event loss. The obtained normalized yield of particles is corrected for detector acceptance, tracking efficiency, TPC–TOF matching efficiencies (for TOF-based analyses), and secondary-particle contamination using simulations based on the reconstruction of Monte Carlo events produced with the \textsc{Pythia}~8.3~\cite{bierlich2022comprehensive} event generator, and GEANT4~\cite{Agostinelli:2002hh} to model the passage of particles through the ALICE detector. 
Within uncertainties, single-particle efficiencies are found to be independent of charged-particle multiplicity, allowing for multiplicity-integrated corrections to be used across all classes. The tracking and TPC–TOF matching efficiencies show a strong \pT dependence. The tracking efficiencies for \pion, \kaon, and \pr are found to be approximately 55\%, 42\%, and 54\%, at \pT $\approx 0.4~\gevcV$, and approximately 65\%, 62\%, and 65\% at \pT $\approx 3~\gevcV$, respectively. The corresponding TOF matching efficiencies are approximately 38\%, 22\%, and 37\%, respectively, at \pT $\approx 0.5~\gevcV$, increasing to about 47\%, 45\%, and 46\% at \pT $\approx 3~\gevcV$. Furthermore, the efficiency for antiparticles is slightly lower than that for particles, mainly due to annihilation processes occurring when antiparticles interact with the detector material. In addition, a correction factor is applied to account for the event selection and vertex-finding efficiency. This correction factor is found to depend primarily on the event multiplicity and is independent of particle species and \pT. The event loss correction is most significant in the lowest multiplicity class (FT0M class X), where it reaches 48\%, and decreases for higher multiplicity classes to approximately 8\% (in FT0M class I). This residual event loss at the highest multiplicity class is primarily driven by strict primary vertex quality requirements and the application of pileup rejection criteria, which can discard a small fraction of valid events. Moreover, the \pT distributions are corrected for signal loss effects. This correction accounts for primary particles that are excluded from the measured sample because of the event or primary-vertex reconstruction and selection criteria. Because low-multiplicity events dominate the event loss, the signal loss correction is most pronounced in the lowest multiplicity class (FT0M class X), where it decreases from approximately 47\% at \(\pT \approx 0.35~\gevcV\) to about 36\% at \(\pT \approx 3~\gevcV\).

Further, the distributions of identified particles contain contributions not only from primary particles, but also from secondary particles originating from weak decays of strange hadrons and from interactions with the detector material and the beam pipe, even after applying track selection criteria. To correct for the residual secondary-particle contamination, the fraction of primary particles is estimated by fitting the distance of closest approach of the track to the primary vertex in the transverse plane, \(\mathrm{DCA}_{xy}\) distributions in \pT bins using three Monte Carlo templates: (i) primary particles, (ii) secondaries from weak decays, and (iii) secondaries from hadronic interactions with the detector material. These templates are obtained from the full simulation and reconstruction chain. This procedure allows for the extraction of the primary particle fraction in the data sample, following the methodology established in previous ALICE measurements~\cite{Abelev:2013haa,Acharya:2018orn}. The contribution from secondary particles decreases with increasing \pT. For \pion, the contribution is about 2.8\% at \pT $\approx 0.2~\gevcV$ and decreases to about 0.5\% at \pT $\approx 4~\gevcV$. For \pr(\pbar), the secondary contribution is largest at low \pT $\approx 0.3~\gevcV$, reaching approximately 10\% (7\%), and decreases to below 2.3\% (1.6\%) at \pT $\approx 4~\gevcV$, while it is negligible for \kaon.

\subsection{Systematic uncertainties}
The sources of systematic uncertainty are grouped into two main classes: those common to both PID techniques and those specific to each method. Common systematic uncertainties arise primarily from tracking efficiency, imperfect description of the material budget in the simulations, and secondary-particle contamination. The uncertainty related to the tracking efficiency is evaluated by varying the main track selection criteria in both data and MC simulations and by repeating the full analysis chain. The nominal track selection requires a maximum $\chi^{2}$/cluster in the ITS (default: $< 36$) and TPC (default: $< 4$), which are varied by $\pm 6$ and $\pm 2$, respectively. Additionally, the selection requires a minimum number of TPC crossed pad rows (default: $> 70$), varied by $\pm 10$. Finally, the selections on the longitudinal and transverse distances of closest approach (\(\mathrm{DCA}_{z}\) and \(\mathrm{DCA}_{xy}\)) are set to default values of $< 2$~cm and $< 7\sigma$, which are varied by $\pm 1$~cm and $\pm 1\sigma$, respectively. Each of these parameters is independently varied to tighter and looser values around the nominal selection, all corrections are recalculated, and the resulting corrected \pT distributions are compared with the nominal one. The largest observed deviation is assigned as the corresponding systematic uncertainty.
Additional common contributions originate from the track matching efficiency between the ITS and the TPC, which is evaluated by varying the matching criteria within reasonable limits and propagating the effect to the final distributions. The systematic uncertainty associated with tracking due to the detector material budget is evaluated by varying the material budget by $\pm10\%$ in the simulation. Uncertainties due to hadronic interactions with detector material are estimated by using different transport models, namely GEANT4~\cite{Agostinelli:2002hh} and FLUKA~\cite{Ferrari:2005zk}. The contribution from secondary-particle contamination is treated as an independent source of systematic uncertainty. It is evaluated by varying the fit range of the \(\mathrm{DCA}_{xy}\) distributions and using alternative fitting algorithms: RooFit~\cite{verkerke2006roofit} and TFractionFitter~\cite{barlow1993fitting}. RooFit employs a likelihood-based fit using template shapes, while TFractionFitter determines the relative fractions of primary and secondary particles through a binned template fit. The maximum deviation observed between these variations is considered as the systematic uncertainty.

Method-dependent uncertainties are evaluated separately for the TPC and TOF-based PID analyses.
For the TOF-based analysis, an additional uncertainty arises from the TPC--TOF matching efficiency, which is evaluated by accounting for residual discrepancies between the data and Monte Carlo matching efficiencies. To evaluate the signal extraction uncertainties, a background-subtracted bin counting approach is employed as a cross-check to the nominal fitting procedure for both PID cases. In this method, the background contribution is estimated from the combined background functions derived in the global fit. This value is subtracted from the measured bin content to isolate the signal, and the resulting signal counts are summed within a defined window $\pm 2 \sigma$ to obtain the yield. The systematic uncertainty is then quantified as the relative deviation between this bin counting based method and the nominal yield derived from the functional fit. 

All individual sources of systematic uncertainty are evaluated as a function of \pT and summed in quadrature to obtain the total systematic uncertainty. A summary of the systematic uncertainties for \pion, \kaon, and \pr, evaluated for the $\mathrm{INEL}{>0}$ event class, is reported in Table~\ref{tab:syspikp}. Furthermore, the multiplicity-uncorrelated components of the uncertainties for each individual analysis are found to be less than 1\%, demonstrating that there is little to no evolution of the systematic effects across the studied multiplicity intervals.

\begin{table}
\caption{Sources of the relative systematic uncertainties of the \pT-differential yields of \pion, \kaon, and \pr. The uncertainties are split into two categories: the common sources and the individual-PID method, for low, intermediate, and high \pT. In the last rows, the maximum (among multiplicity classes) total systematic uncertainty is reported.}
\label{tab:syspikp}
\centering
\begin{tabularx}{\textwidth}{p{5.3cm} | *{3}{Y} | *{3}{Y} | *{3}{Y}} % Added vertical lines here
\toprule
     & \multicolumn{9}{c}{Uncertainty (\%)} \\
\midrule
    \pT (\gevcV)   &  0.3 & 0.5 & 4.0 & 0.3 & 0.5 & 3.0 & 0.3 & 0.7 & 4.0 \\
\midrule
    {\bf Common sources} &  \multicolumn{3}{c|}{\pion} & \multicolumn{3}{c|}{\kaon} & \multicolumn{3}{c}{\pr} \\ % Added to multicolumns
\midrule
    Correction for secondaries & 0.6 & 0.07 & 0.05 & -- & -- & -- & 3.4 & 0.2 & 0.7 \\
    Hadronic interactions & 1.3 & 1.1 & 1.1 & 1.9 & 1.1 & 1.1 & 0.8 & 0.9 & 1 \\
    \pT resolution & 1.3 & 1.1 &  & 1.9 & 1.1 &  &  & 0.9 &  \\
    Material budget & 1.3 & 1.4 & 1.7 & 0.9 & 0.7 & 2.5 & 4.1 & 1.6 & 2.0 \\
    ITS--TPC matching efficiency  & 2 & 2 & 2 & 2 & 2 & 2 & 2 & 2 & 2 \\
    Track cut variation & 0.4 & 0.3 & 0.3 & 0.2 & 0.3 & 0.3 & 0.8 & 0.5 & 0.9 \\
\midrule
    {\bf Method-dependent source} & \multicolumn{3}{c|}{\pion} & \multicolumn{3}{c|}{\kaon} & \multicolumn{3}{c}{\pr} \\ % Added to multicolumns
\midrule
    PID with TPC & 1.1 & 1.5 &  & 1.9 & 2.5 &  & 1.5 & 2.1 &  \\
    PID with TOF &  & 3.3 & 5.6 &  & 3.1 & 8.8 &  & 3  & 5.5 \\
    TPC--TOF matching efficiency  &  & 2.2 & 2.6 &  & 2.2 & 1.1 &  & 2.2 & 2.6 \\
\midrule
    {\bf Total} & \multicolumn{3}{c|}{\pion} & \multicolumn{3}{c|}{\kaon} & \multicolumn{3}{c}{\pr} \\ % Added to multicolumns
\midrule
    Total & 3.4 & 4.6 & 7.2 & 3.5 & 4.3 & 9.4 & 6 & 5.1 & 6.3 \\
\bottomrule
\end{tabularx}
\end{table}

\section{Results}
\label{results}
\begin{figure}
        \begin{center}
        \includegraphics[width=.48\textwidth]{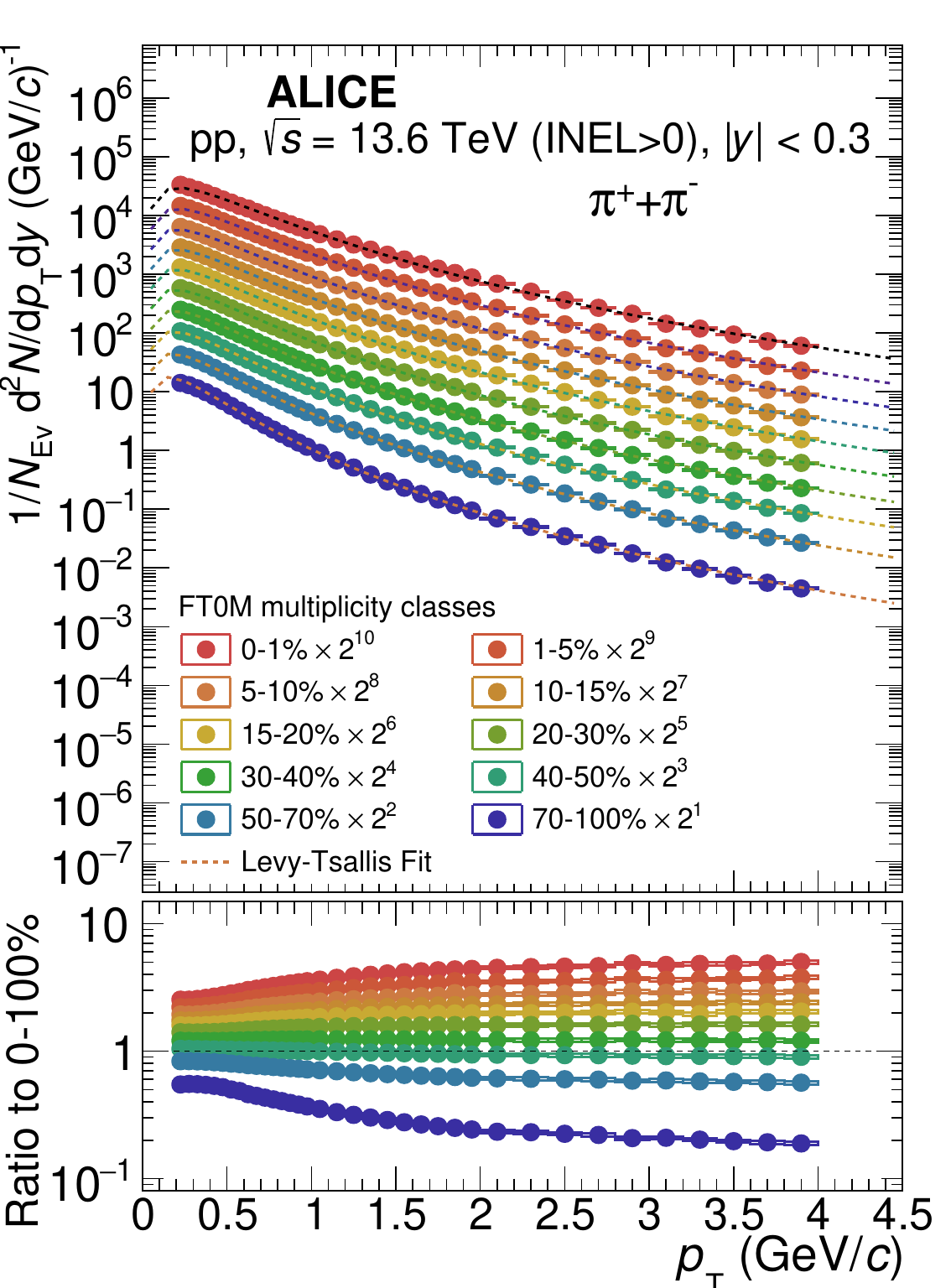}
        \includegraphics[width=.48\textwidth]{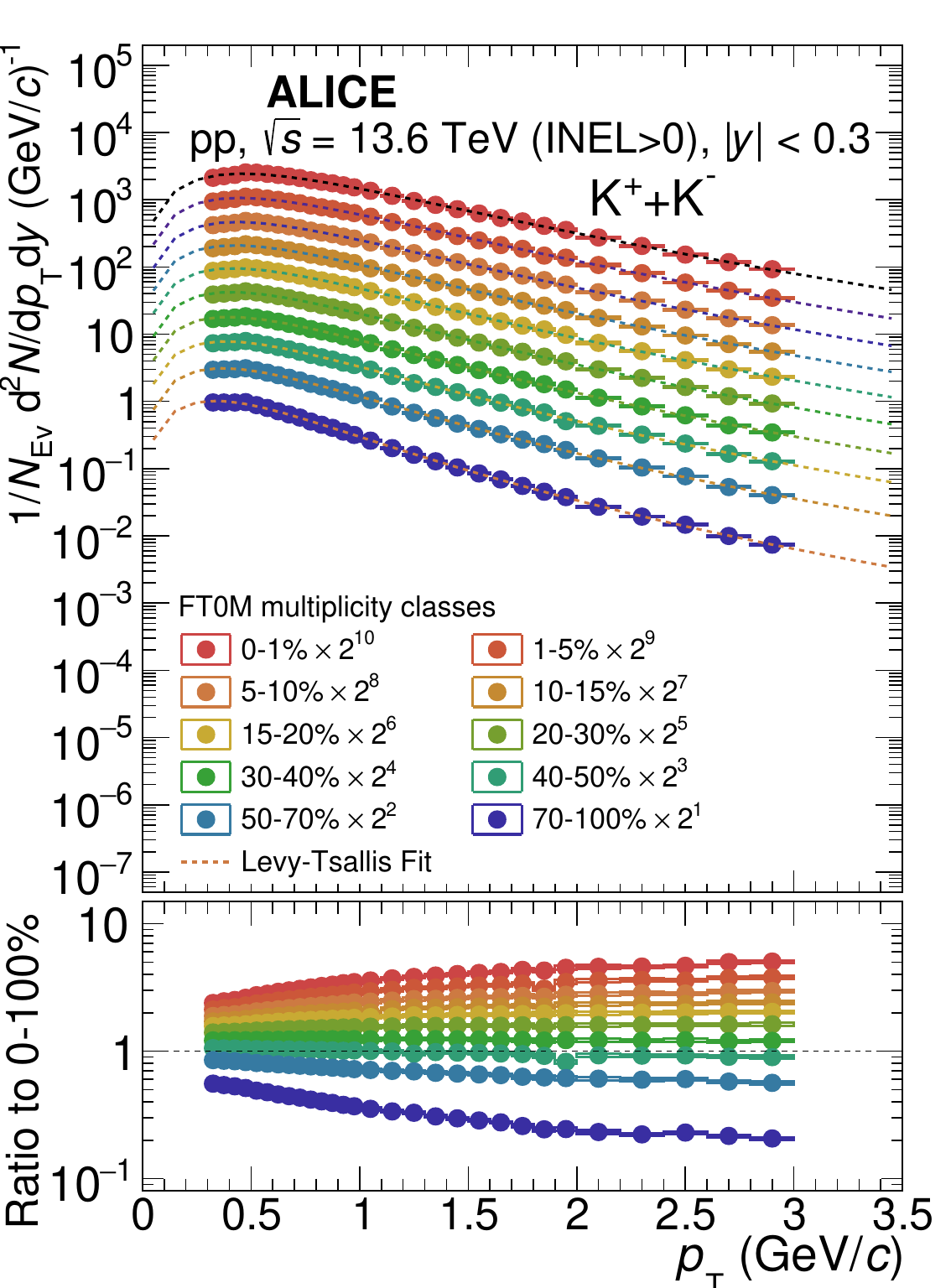}
        \includegraphics[width=.48\textwidth]{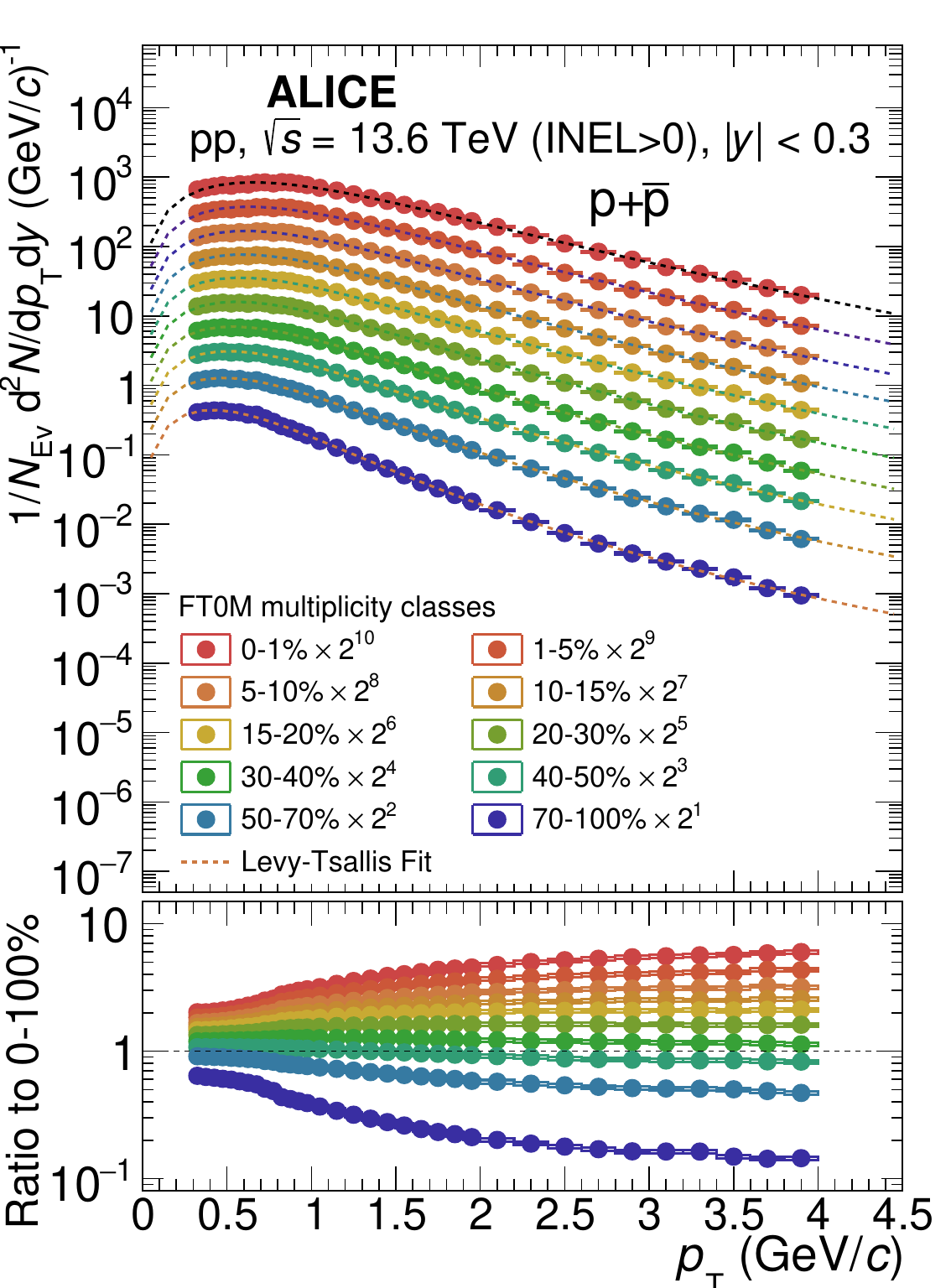}
        \caption{Transverse momentum distributions of \pion, \kaon, and \pr in pp collisions at \cme{13.6} for different FT0M multiplicity event classes. \pT distributions are scaled by powers of 2 to improve visibility. Statistical and systematic uncertainties are shown as error bars and boxes around the data points, respectively. The dotted lines represent L\'evy-Tsallis fits defined in \eq{eq:tsali}. The corresponding ratios to INEL$>$0 distributions are shown in the bottom panels.}
        \label{fig:Spectra}
        \end{center}
\end{figure}

Figure~\ref{fig:Spectra} shows the \pT distributions of \pion, \kaon, and \pr in FT0M multiplicity classes in pp collisions at \cme{13.6}. The bottom panels in \fig{Spectra} present the ratios of the \pT distributions in each multiplicity class to the multiplicity-integrated ones. The multiplicity dependence of these ratios reveals a hardening of the distributions across multiplicity classes. From the upper panels of the same figure, it can be observed that the measured \pT distributions become harder with the particle mass, and the effect is more pronounced for protons. A similar hardening of the \pT distributions has been reported in \pp and \ppb collisions~\cite{ALICE:2020nkc,Adam:2016bvp}, and is a well-known feature of \pbpb collisions at LHC energies~\cite{Adam:2015kca}. In heavy-ion collisions, such behavior is well described by hydrodynamic models, in which it originates from a collectively expanding thermal source.

\begin{figure}
        \begin{center}
        \includegraphics[width=.49\textwidth]{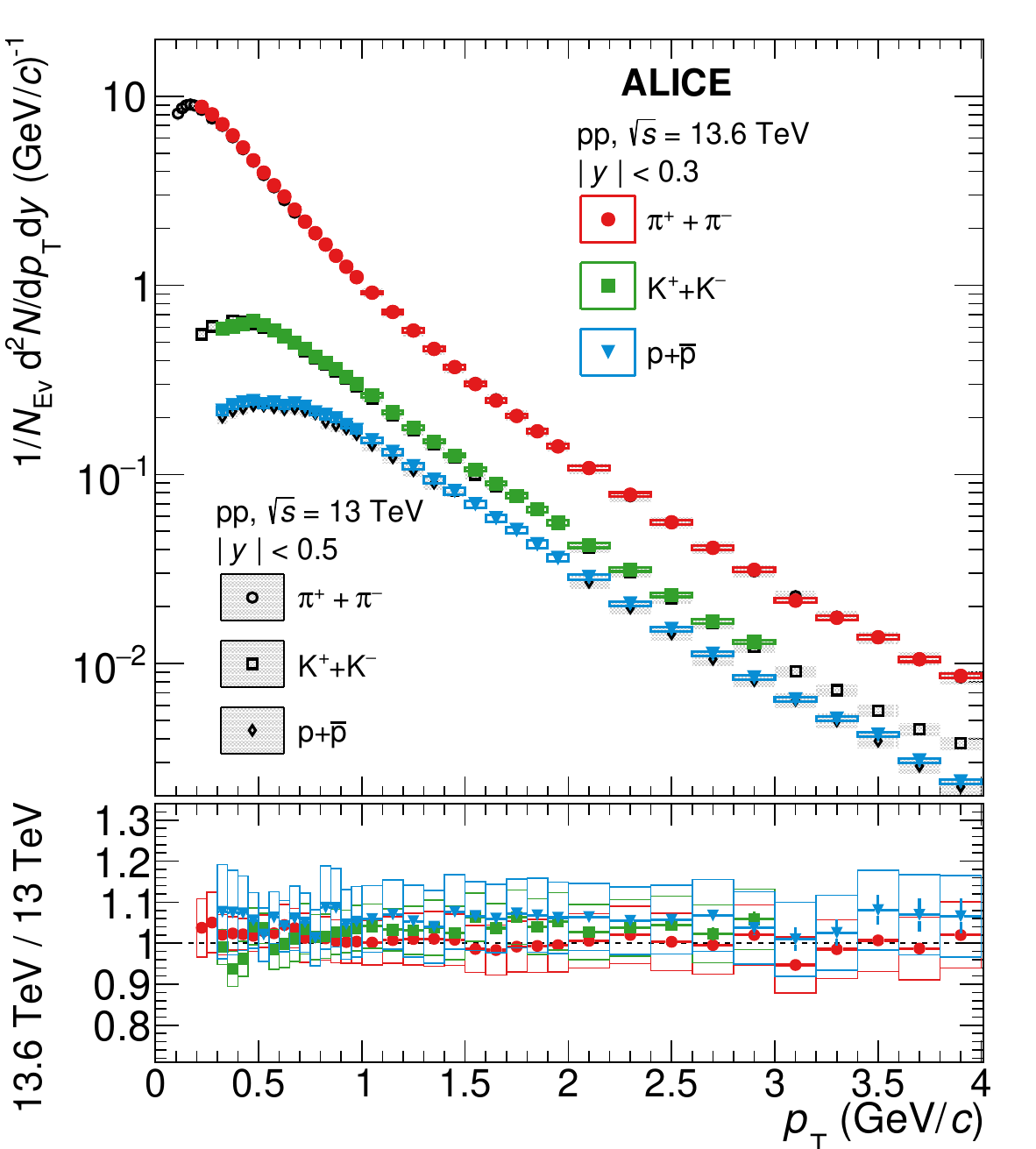}
        \caption{\pT distributions of \pion, \kaon, and \pr in inelastic pp collisions at \cme{13.6} compared with its equivalent at \cme{13}~\cite{alice2020production}. Statistical and systematic uncertainties are shown as error bars and boxes around the data points, respectively. The corresponding ratios of Run~3 to Run~2 distributions are shown in the bottom panel. The vertical error bars and the empty boxes in the bottom panel represent the propagated statistical and total uncertainties respectively.}
        \label{fig:Spectra_inel}
        \end{center}
\end{figure}

To establish a baseline for the present study, the multiplicity-integrated \pT distributions of \pion, \kaon, and \pr at \cme{13.6} are compared with previous ALICE measurements at \cme{13} for inelastic (INEL) \pp collisions~\cite{alice2020production} to provide context for the measurements reported in this paper. \fig{Spectra_inel} shows this comparison, with the bottom panel illustrating the ratio of the yields measured at 13.6 TeV to those at 13 TeV. The ratios confirm that the spectral shapes are consistent between the two collision energies.

\begin{figure}[!ht]
        \begin{center}
        \includegraphics[width=.49\textwidth]{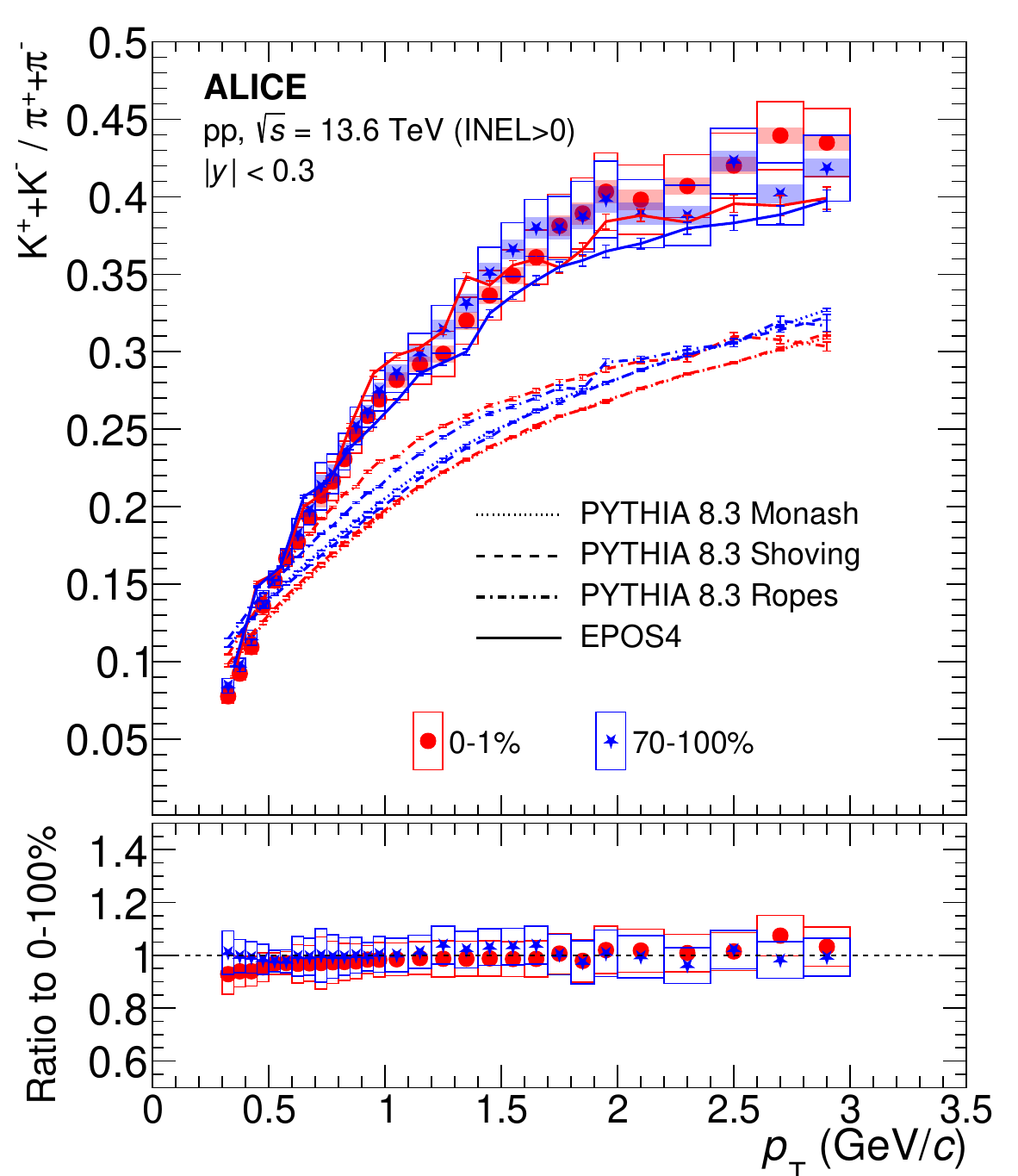}
        \includegraphics[width=.49\textwidth]{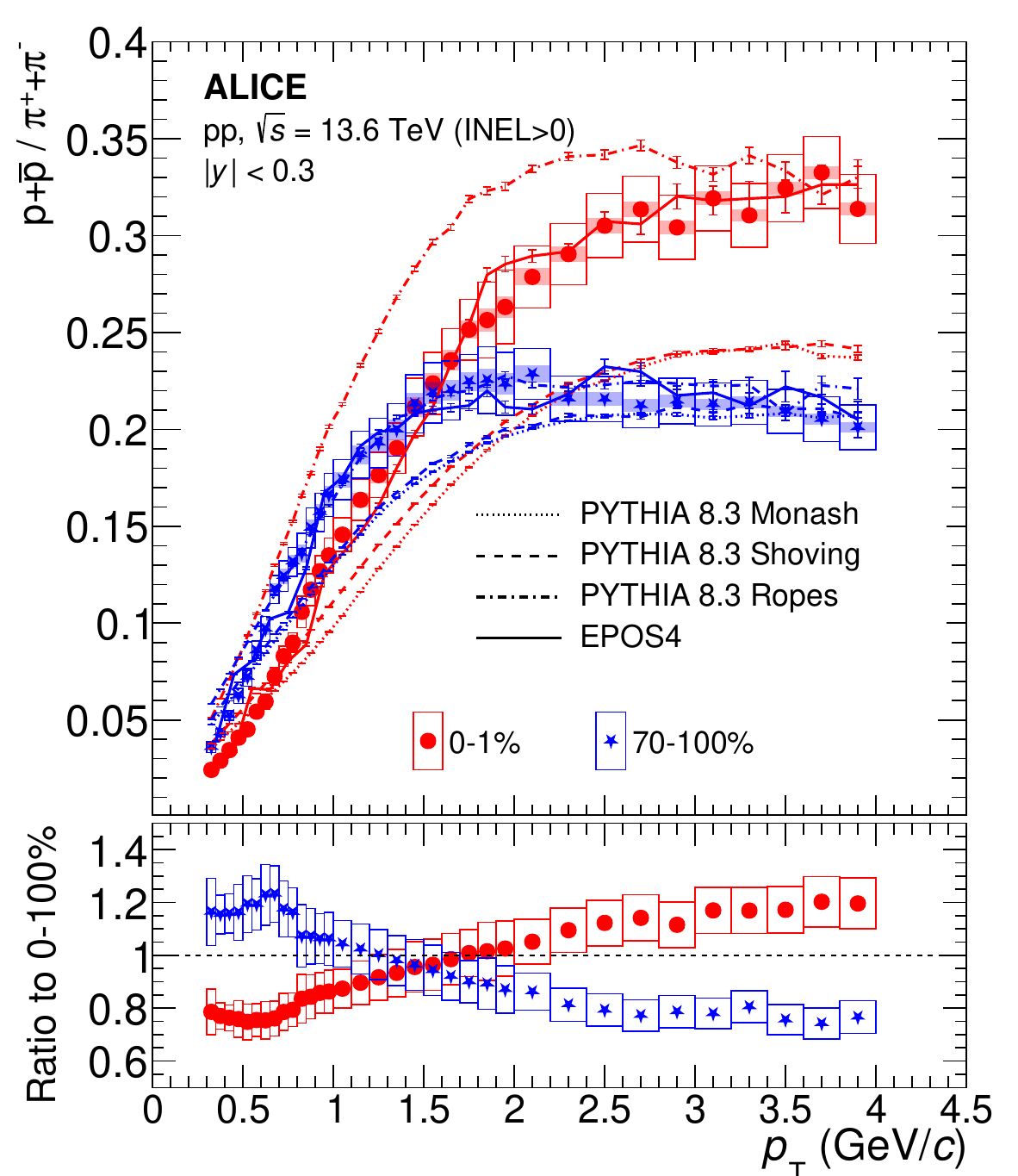}
        \caption{\kaon/\pion (left) and \pr/\pion (right) ratios as a function of 
        \pT measured in pp collisions at $\sqrt{s}$ = 13.6 TeV and compared with \textsc{Pythia}~8.3 Monash, Shoving and Ropes configurations along with \textsc{Epos4}. The vertical bars (hidden within the marker due to small values), the shaded areas, and the open boxes represent statistical, multiplicity-uncorrelated, and total systematic uncertainties respectively. The vertical error bar on the lines represents statistical error of the MC prediction.}
        ~\label{fig:pTRatios}
        \end{center}
\end{figure}

The \pT-differential particle yield ratios are shown in \fig{pTRatios} 
for the highest and lowest FT0M multiplicity classes. The double ratios reported in the bottom panels of \fig{pTRatios} illustrate the relative modification of the particle-to-pion ratios in the highest and lowest multiplicity classes with respect to the multiplicity-integrated event class. The \kaon/\pion ratios exhibit no significant dependence on event multiplicity, a trend that aligns with previous observations made in \pp collisions at \cme{13}~\cite{Bencedi:2019ckh}. This apparent stability across the multiplicity classes suggests that the mechanisms responsible for kaon and pion production remain largely unaffected by increasing multiplicity. In contrast, the \pr/\pion ratio exhibits a pronounced multiplicity dependence. At low \pT, the ratio measured in the high-multiplicity event class is suppressed relative to those observed in the low-multiplicity and multiplicity-integrated event classes. This relative suppression gradually changes into a relative enhancement at intermediate \pT, where the \pr/\pion ratio increases with \pT. This trend is consistent with radial flow effects, commonly observed in \pbpb collisions, in which an expanding medium drives heavier particles, such as protons, to higher transverse momenta than lighter particles, such as pions. This suggests that certain final-state features in high-multiplicity \pp events exhibit qualitative similarities to those observed in \ppb and \pbpb systems. 
\\
The measured ratios are compared with model predictions obtained using the \textsc{Pythia}~8.3 and \textsc{Epos4}~\cite{Werner:2023epos4} event generators.  The \textsc{Pythia}~8.3 event generator is based on the Lund String Model ~\cite{Andersson:1983ia}, which describes hadronization through the fragmentation of color strings into hadrons. Three different configurations of \textsc{Pythia}~8.3, Monash, Shoving and Ropes, are used. The \textsc{Pythia}~8.3 Monash tune\cite{Skands:2014pea} provides a general-purpose description of soft and hard QCD processes and includes the Multiparton Interactions based color reconnection (CR) mechanism, where color strings are allowed to reconnect to minimize the total string length, leading to modified hadronization topologies~\cite{Ortiz:2013yxa}. Color reconnection effectively increases the \pT of produced hadrons and introduces a mass-dependent hardening of particle distributions, thereby reproducing qualitatively several collective-like features observed in high-multiplicity pp collisions. In complement, \textsc{Pythia}~8.3 Shoving~\cite{Bierlich:2017vhg} incorporates repulsive interactions between overlapping color strings. These string–string interactions generate an additional transverse push during hadronization, resulting in enhanced collective-like effects and a stronger mass-dependent modification of the final-state particle distributions. The \textsc{Pythia}~8.3 Ropes configuration~\cite{Bierlich:2014xba} incorporates the color rope mechanism, in which the spatial overlap of several Lund strings at hadronization time leads to the formation of ropes with a higher effective string tension. This increased tension enhances the production of strange quarks and diquarks, subsequently leading to an increased yield of strange hadrons. The event classification in simulations is performed using the number of primary charged particles generated at forward and backward pseudorapidities as equivalently covered by the FT0 detector, consistent with the procedure used for data. \fig{pTRatios} shows that while all configurations of \textsc{Pythia}~8.3 capture the broad increasing trend of the \pT-dependent \kaon/\pion and \pr/\pion ratios with event multiplicity, they systematically underestimate the experimental results and fail to quantitatively describe the data or capture the exact shape of the distributions. For instance, at \(\pT \approx 1~\gevcV\) in the highest (lowest) FT0M multiplicity class, the measured \kaon/\pion ratio is 39\% (35\%), 38\% (38\%), and 21\% (28\%) higher than the predictions from the \textsc{Pythia}~8.3 Monash, Shoving, and Ropes configurations, respectively. Similarly, the measured \pr/\pion ratio at the same \pT deviates from the respective model predictions by 39\% (28\%), 24\% (25\%), and 62\% ($<$1\%). While the data-to-model discrepancy increases further at higher \pT for the \kaon/\pion ratio and for the \pr/\pion ratio in the highest multiplicity class, the model prediction provides a noticeably better description of the \pr/\pion ratio at high \pT in the lowest multiplicity class. Furthermore, the color rope mechanism yields predictions closely resembling the Monash and Shoving configurations for the \kaon/\pion ratio, yet shows a different behavior for the \pr/\pion ratio. Such a discrepancy suggests that the CR, Shoving, and color-rope mechanisms alone are not sufficient to reproduce the experimental data points. 

A different approach in the description of collective effects is incorporated into \textsc{Epos4}~\cite{Werner:2023epos4}, an MC model that implements the initial partonic scatterings through a Pomeron-based Gribov–Regge scheme and dynamically separates the system into a dense ‘core’ and a diluted ‘corona’. The core establishes the high density required to enhance strange-hadron yields, while its subsequent hydrodynamic evolution drives a collective radial expansion that introduces characteristic mass-dependent spectral modifications. These mechanisms are well aligned with the experimental signatures observed in small systems~\cite{Werner:2023epos4}. From \fig{pTRatios}, it can be observed that \textsc{Epos4} predictions show a better quantitative agreement with the measured \kaon/\pion and \pr/\pion ratios compared with \textsc{Pythia}~8.3. For the \textsc{Epos4} model at \(\pT \approx 1~\gevcV\), the predicted \kaon/\pion and \pr/\pion ratios are fully compatible with the experimental data within the uncertainties (within $1\sigma$) for both the highest and lowest FT0M multiplicity classes. This agreement highlights the success of the model and suggests that the inclusion of collective, medium-like dynamics significantly influences particle production even in small collision systems such as \pp.

To calculate the average transverse momentum (\mpT), and \pT-integrated yields (\mdNdy), the \pT distributions reported in \fig{Spectra} are extrapolated to zero and infinite momentum, by fitting them with a L\'evy-Tsallis function (\eq{eq:tsali})~\cite{Tsallis:1988ws,ALICE:2020nkc}
\begin{equation}
\frac{{\rm d}^{2} N}{{\rm d} p_{\rm{T}} {\rm d} y} = p_{\rm{T}} \frac{{\rm d} N}{{\rm d} y} \frac{(n - 1) (n - 2)}{n C (n C + m_{0} (n - 2))} \left(  1 + \frac{m_{\rm{T}} - m_{0}}{n C} \right)^{-n},
\label{eq:tsali}
\end{equation}
where $m_{\rm{T}} = \sqrt{p_{\rm{T}}^{2} + m_{0}^{2}}$, $m_{0}$ is the particle rest mass and $C$, $n$, and the yield (\mdNdy) are the free parameters. The extrapolated fractions at low \pT contribute approximately 21.76\% (29.04\%) for \pion, 14.82\% (23\%) for \kaon, and 8.13\% (17.14\%) for \pr in the highest (lowest) multiplicity classes.
Additionally, various functional forms such as \( m_T \)-exponential, \pT-exponential, Fermi--Dirac, Bose--Einstein, and  Boltzmann distributions~\cite{acharya2023measurement} are used to estimate the systematic uncertainty associated with the choice of function used for the extrapolation.
The statistical uncertainties on the \mdNdy and \mpT are calculated by coherently shifting the values of each \pT-distribution point by a fraction of its statistical uncertainty, where the fractions were randomly sampled from Gaussian distribution and the corresponding \dNdy and \mpT values are recalculated. After 1000 iterations, the statistical uncertainties are obtained from the standard deviations of the resulting \dNdy and \mpT distributions as described in Ref.~\cite{Acharya:2018orn, ALICE:2020nkc}.
To evaluate the systematic uncertainties of the integrated yields, the fit procedure is repeated by varying the measured points within $1\sigma$, resulting in the largest and smallest \mdNdy values measurable within the uncertainties.
The values of \mdNdy for all the multiplicity classes are reported in Tab.~\ref{tab:integrated_yields_combined}.
\begin{table}[!h]
    \centering
    \caption{Integrated yields ($\mathrm{d}N/\mathrm{d}y$) for \pion, \kaon, and \pr across different multiplicity classes. The first uncertainty represents the statistical error, while the second denotes the systematic uncertainty.}
    \label{tab:integrated_yields_combined}
    \begin{tabular}{c c c c}
    \toprule
    Multiplicity class & \mdNdy (\pion) & \mdNdy (\kaon) & \mdNdy (\pr) \\
    \midrule
    I    & $19.869 \pm 0.0003 \pm 1.037$ & $2.722 \pm 0.0002 \pm 0.062$ & $1.121 \pm 0.0001 \pm 0.011$ \\
    II   & $16.877 \pm 0.0006 \pm 1.095$ & $2.306 \pm 0.0003 \pm 0.059$ & $0.962 \pm 0.0002 \pm 0.011$ \\
    III  & $14.535 \pm 0.0006 \pm 0.970$ & $1.959 \pm 0.0002 \pm 0.052$ & $0.827 \pm 0.0001 \pm 0.009$ \\
    IV   & $12.907 \pm 0.0005 \pm 0.878$ & $1.722 \pm 0.0002 \pm 0.047$ & $0.734 \pm 0.0001 \pm 0.009$ \\
    V    & $11.669 \pm 0.0005 \pm 0.805$ & $1.542 \pm 0.0002 \pm 0.043$ & $0.664 \pm 0.0001 \pm 0.008$ \\
    VI   & $10.185 \pm 0.0003 \pm 0.704$ & $1.335 \pm 0.0001 \pm 0.037$ & $0.580 \pm 0.0001 \pm 0.007$ \\
    VII  & $8.604 \pm 0.0004\pm 0.618$  & $1.111 \pm 0.0001 \pm 0.032$ & $0.490 \pm 0.0001 \pm 0.007$ \\
    VIII & $7.324 \pm 0.0003 \pm 0.537$  & $0.924 \pm 0.0001 \pm 0.027$ & $0.413 \pm 0.0001 \pm 0.006$ \\
    IX   & $5.746 \pm 0.0002 \pm 0.422$  & $0.699 \pm 0.0001 \pm 0.022$ & $0.320 \pm 0.0001 \pm 0.005$ \\
    X    & $3.639 \pm 0.0002 \pm 0.276$  & $0.423 \pm 0.0001 \pm 0.014$ & $0.203 \pm 0.0001 \pm 0.004$ \\
    \bottomrule
    \end{tabular}
\end{table}

For the \mpT systematic uncertainty, the fit procedure is repeated on the hardest and softest \pT distributions obtained by shifting each data point within $1 \sigma$, as described in~\cite{Acharya:2018orn, ALICE:2020nkc}.
\par
\begin{figure}[!ht]
        \begin{center}
        \includegraphics[width=\textwidth]{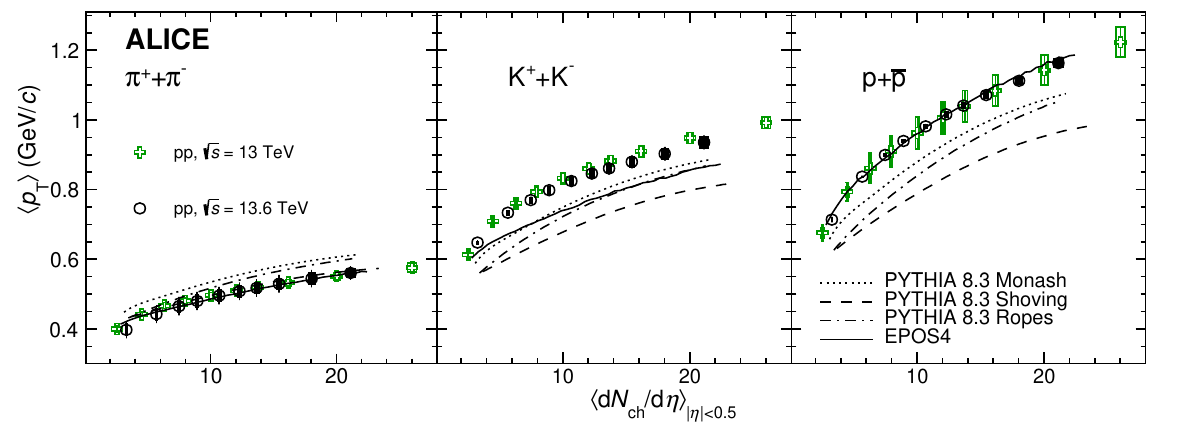}
        \caption{Average transverse momentum \mpT of \pion, \kaon, and \pr as a function of charged-particle multiplicity density (\mdNde) in different multiplicity classes measured in \pp collisions at \cme{13}~\cite{ALICE:2020nkc} and 13.6 TeV. Open (shaded) boxes represent total (multiplicity-uncorrelated) systematic uncertainties. Black lines represent predictions for \pp collisions at \cme{13.6} from \textsc{Epos4} and various \textsc{Pythia}~8.3 configurations.}
        \label{fig:meanpt}
        \end{center}
\end{figure}
\begin{figure}
  \begin{center}
    \includegraphics[width=.9\textwidth]{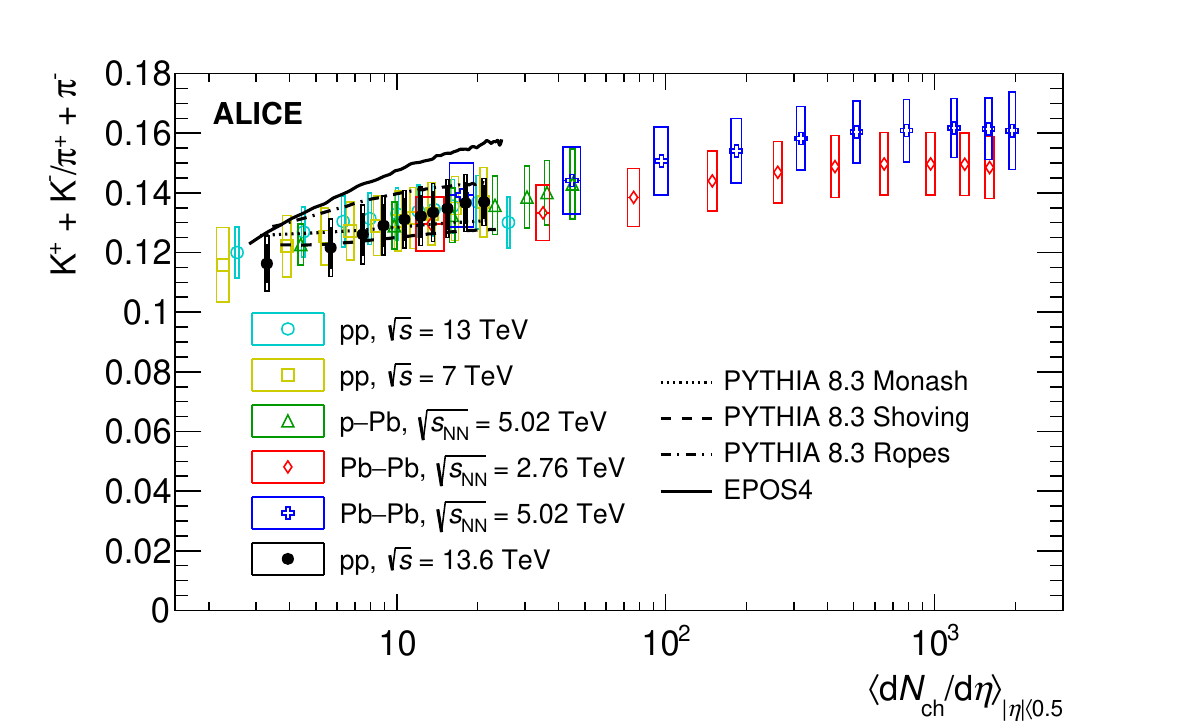}
    \includegraphics[width=.9\textwidth]{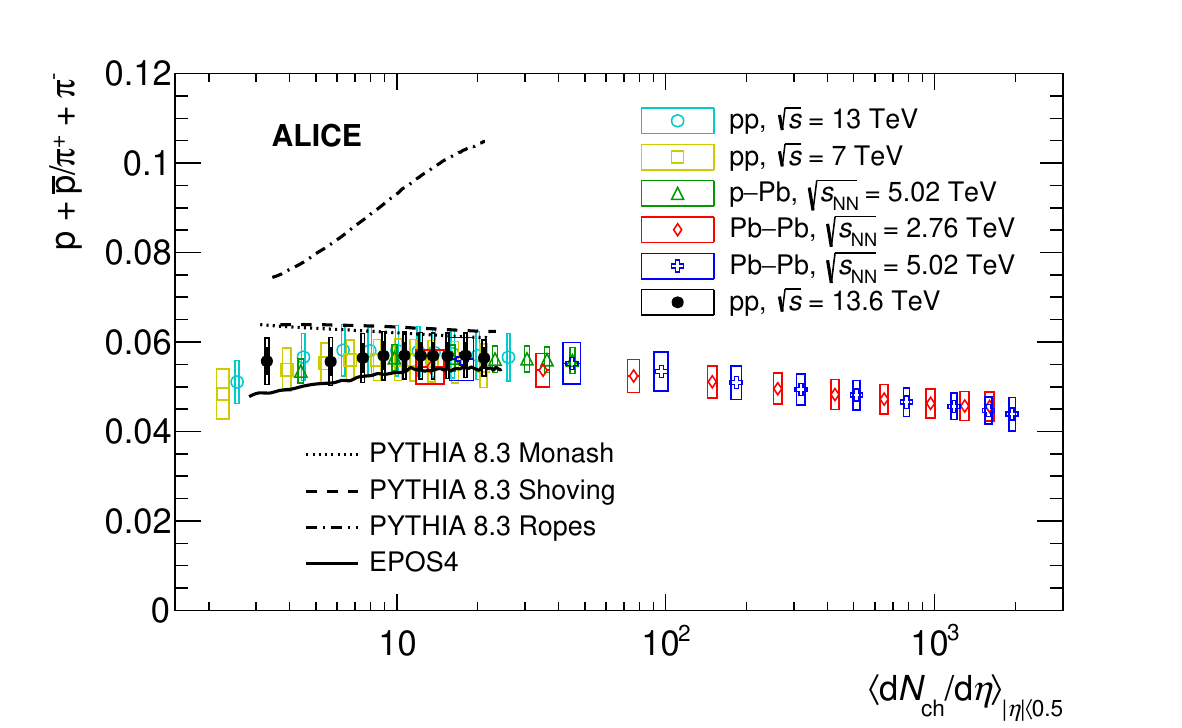}
    \caption{\pT-integrated \kaon/\pion and \pr/\pion ratios 
    as a function of charged-particle multiplicity density measured in \pp, \ppb, and \pbpb ~\cite{Acharya:2018orn,ALICE:2020nkc,Adam:2016dau,Abelev:2013vea,Acharya:2019yoi} collisions at different center-of-mass energies. Empty (filled) boxes represent total (multiplicity uncorrelated) systematic uncertainties. Black lines represent predictions from different event generators for \pp collisions at \cme{13.6}.}
    \label{fig:IntPartRatioVsMulti}
  \end{center}
\end{figure}
\fig{meanpt} shows the \mpT of \pion, \kaon, and \pr as a function of \mdNde in \pp collisions at \cme{13.6}. The results are compared with those from pp collisions at \cme{13} (green open markers)~\cite{ALICE:2020nkc}. On the one hand, the multiplicity range covered by the FT0M estimator is smaller with respect to the Run~2 estimator V0M. On the other hand, the new measurements show reduced systematic uncertainties. The reduced rapidity window leads to an improved PID performance. The systematic uncertainty associated with proton PID at $\pT \approx 4~\gevcV$ is reduced by nearly a factor of four, decreasing from 21\%~\cite{ALICE:2020nkc} in the Run 2 analysis to 5.5\% in the present measurement. As a result, the measured \mpT of \pr exhibits a reduced uncertainty compared with the corresponding measurement at \cme{13}.  A distinct mass ordering pattern is observed in \mpT among the various particle species studied. In particular, \pr exhibits the highest \mpT values, followed by \kaon and then \pion, which is consistent with their mass hierarchy. This behavior is often interpreted as a manifestation of collective radial flow effects, where heavier particles receive a larger transverse momentum boost due to their greater inertia in an expanding medium~\cite{Acharya:2019yoi}. Such mass ordering trends have been previously reported in \pp collisions at lower energies  (by ALICE,~\cite{Acharya:2018orn} and by CMS collaboration,~\cite{Chatrchyan:2012qb}) and in \ppb collisions (ALICE,~\cite{Abelev:2013haa}), and also for strange hadrons in pp collisions (ALICE,~\cite{Acharya:2019kyh,ALICE:2025aqz,ALICE:2025xji}).
This extends earlier observations and indicates that final-state effects traditionally associated with heavy-ion collisions may also manifest in small collision systems over a broader multiplicity range. Further, \textsc{Pythia}~8.3 Monash significantly overestimates the \mpT of \pion and underestimates those of \kaon and \pr over the entire multiplicity range. For instance, in the highest (lowest) multiplicity class, the measured \mpT of \pion is approximately 9\% (14\%) lower than the Monash prediction, while the measured \mpT for \kaon and \pr are 6\% (6\%) and 8\% (3\%) higher, respectively. Since heavier hadrons (\kaon, \pr) are particularly sensitive to radial-flow-like effects, the Monash configuration fails to generate sufficient mass-dependent hardening of the distributions at high multiplicity. The \textsc{Pythia}~8.3 Shoving configuration, which, on the other hand, introduces additional repulsive string–string interactions as an attempt to mimic collective behavior, shows a modest improvement in reproducing the \mpT of \pion, bringing the prediction to within 1\% (9\%) of the experimental values. Nevertheless, it still underpredicts the values of \mpT of \kaon and \pr, with the data exceeding the predictions by 16\% (15\%) and 20\% (13\%), respectively.
Similarly, for the measured \mpT of \pion is 7\% (9\%) lower than the \textsc{Pythia}~8.3 Ropes configuration prediction, while the \kaon and \pr data remain 7\% (14\%) and 9\% (12\%) higher, respectively. In contrast, \textsc{Epos4} exhibits a better agreement with the measured \mpT values, particularly for \pion and \pr, where it quantitatively reproduces the experimental data points of \mpT with multiplicity. At the highest multiplicity, the \textsc{Epos4} predictions for the \mpT are compatible with the experimental data within $1\sigma$ for both \pion and \pr yields. In the lowest multiplicity class, while the model remains compatible with the \pion data at the $1\sigma$ level, it overestimates the proton \mpT by approximately $4\sigma$. This good description of the experimental results arises from two key physics ingredients: (i) the hydrodynamic evolution of the core, which generates strong collective radial flow and naturally produces a mass-ordered hardening of the distributions, and (ii) the microcanonical hadronization of the core fluid droplets. In the small volumes characteristic of \pp collisions, this microcanonical treatment imposes strict local conservation of energy, momentum, and quantum numbers, which strongly influences the production of heavier particles and baryons such as protons~\cite{werner2024core}. However, while the \textsc{Epos4} framework describes the \mpT of \pion and \pr very well, it tends to underestimate the \mpT of \kaon, with the data remaining 8\% (3\%) higher than the model. This indicates that the modeling of strangeness--mass interactions or the interplay between the core and corona components for strange mesons may not be fully optimized in \textsc{Epos4}.

Furthermore, the \pT-integrated \kaon/\pion and \pr/\pion yield ratios in \pp collisions at \cme{13.6} are calculated and plotted in~\fig{IntPartRatioVsMulti} along with those measured in \pp collisions at \cme{7}~\cite{Acharya:2018orn}, at \cme{13}~\cite{ALICE:2020nkc} but also in \ppb collisions at \cmenn{5.02}~\cite{Adam:2016dau} and in \pbpb collisions at \cmenn{2.76}~\cite{Abelev:2013vea} or \cmenn{5.02}~\cite{Acharya:2019yoi}. From the top panel of ~\fig{IntPartRatioVsMulti}, it can be observed that the multiplicity-dependent \kaon/\pion ratio exhibits a rise with increasing event multiplicity, a well-established signature of strangeness enhancement. 
In contrast, from the bottom panel of ~\fig{IntPartRatioVsMulti}, it can be seen that the multiplicity-dependent \pr/\pion ratio shows a mild but systematic decrease with multiplicity after \mdNde $\approx 10-20$. This trend is consistent with expectations from hadronic rescattering, particularly baryon–antibaryon annihilation, which reduces \pr yields more strongly than \pion yield. As multiplicity—and therefore system density—increases, annihilation becomes more effective, leading to a downward evolution of \pr/\pion~\cite{Acharya:2019yoi}.

Both the \textsc{Pythia}~8.3 Monash and Shoving configurations predict a flat behavior for the \kaon/\pion ratio. While the model predictions are compatible with the data, considering the systematic uncertainties, the models do not fully capture the observed rising trend. For the highest (lowest) multiplicity class, the Monash configuration underestimates (overestimates) the central data values by approximately 4.6\% (8\%), while the Shoving configuration underestimates (overestimates) by 6.7\% (5.3\%). This limitation arises because strangeness production in these \textsc{Pythia}~8.3 configurations originates solely from string fragmentation, without any thermal enhancement or hydrodynamic evolution. \textsc{Epos4}, on the other hand, successfully reproduces the qualitative enhancement of the \kaon/\pion ratio with multiplicity, although it tends to overestimate the absolute magnitude by 15\% (10.7\%) in the highest (lowest) multiplicity class. This reflects the model’s inclusion of a hydrodynamic core and microcanonical hadronization, which naturally increase strangeness production but may slightly overshoot the strange-meson yield in small systems. Similarly, the \textsc{Pythia}~8.3 Ropes configuration, by incorporating an enhanced effective string tension, captures the rising trend of the \kaon/\pion ratio and describes the data well, overestimating the yields by 4.4\% (10.7\%) at the highest (lowest) multiplicity.

For the \pr/\pion ratio, the \textsc{Pythia}~8.3 Monash, Shoving, and Ropes configurations overpredict the measurements due to the absence of realistic baryon annihilation channels and a medium-driven baryon suppression. Specifically, the Monash and Shoving configurations overestimate the data by 8\% and 10.5\% (14.5\% and 14.4\%) at the highest (lowest) multiplicity. This disagreement increases for  \textsc{Pythia}~8.3 Ropes configurations to 85\% (33\%). \textsc{Epos4}, by incorporating microcanonical hadronization, which inherently suppresses baryon production in small volumes, and a hadronic cascade, where baryon--antibaryon annihilation further reduces low-\pT proton yields, qualitatively reproduces the observed multiplicity trend, underestimating the data by 4.5\% (14\%) at the highest (lowest) multiplicity, which remains broadly consistent with the experimental uncertainties.

\section{Summary}
\label{sum}
The \pT distributions of \pion, \kaon, and \pr in \pp collisions at \cme{13.6} are reported as a function of the charged-particle multiplicity. The distributions exhibit a hardening with increasing event multiplicity; this effect follows a mass ordering, being more prominent for protons than for pions. Furthermore, the \pT-differential \pr/\pion ratio for \pT$>1.5$ \gevcV increases with multiplicity. This behavior resembles features observed in heavy-ion collisions. The \pT-dependent \kaon/\pion ratio remains largely insensitive to multiplicity, indicating that meson and baryon yields are differently affected by final-state interactions. The \pT-dependent \kaon/\pion and \pr/\pion ratios are qualitatively reproduced by all the \textsc{Pythia}8.3 configurations, although their yields are systematically underestimated for the Monash and the Shoving configurations and overestimated for Rope configuration. In contrast, \textsc{Epos4} provides a better quantitative agreement, accurately capturing the shapes and the relative enhancement of strange and baryonic species.

The \mpT of all identified particle species increases with multiplicity, showing mass ordering, a feature of radial flow. These multiplicity-dependent trends are consistent with those observed in \pp collisions at \cme{13}. The measurements at \cme{13.6} benefit from a large data sample collected in the LHC Run 3. This leads to an improved precision, resulting in a relative reduction of the systematic uncertainties by approximately 37\% at \pT $\approx 3$~\gevcV, particularly for protons compared with previous results at \cme{13}. The evolution of \mpT with event multiplicity is better described by \textsc{Epos4}, which reproduces the observed mass ordering and rise of \mpT for both \pion and \pr, showing collective radial flow effect in small systems, while the \textsc{Pythia}8.3 configurations underestimate the values of \mpT of \kaon and \pr. The multiplicity dependence of the \pT-integrated \kaon/\pion and \pr/\pion ratios is independent of the collision energy in the explored energy range. The measurements are consistent with the established trends observed in \pp, \ppb, and \pbpb systems across the \cmenn{2.76-13} range. These results indicate that, at the LHC energies, the charged-particle multiplicity density may be the primary variable governing the chemical composition of primary hadrons. The detailed evolution with multiplicity exhibits species-dependent features: while the \kaon/\pion ratio increases smoothly with increasing particle density, the \pr/\pion ratio changes slope around \mdNde $\approx 10-20$, suggesting that the multiplicity scaling is not strictly uniform across all hadron species. 
\\A consistent picture emerges from the \pT-integrated yield ratios: only \textsc{Pythia}8.3 Ropes configuration was able to capture the multiplicity-dependent increase of the \kaon/\pion ratio and all the tested \textsc{Pythia}8.3 configurations overpredict the \pr/\pion ratio, whereas \textsc{Epos4} reproduces the measured trends within uncertainties. These results collectively indicate that models incorporating collective, medium-like dynamics, such as \textsc{Epos4}, provide a more realistic description of particle production in pp collisions.

%%%%%%%%%%%%%%%%%%%%%%%%%%%%%%%%
% end main text 
%%%%%%%%%%%%%%%%%%%%%%%%%%%%%%%%

%%%%% acknowledgements - handled by EB chairs 
\newenvironment{acknowledgement}{\relax}{\relax}
\begin{acknowledgement}
\section*{Acknowledgements}
% add specific acknowledgements here 
% ...but please don't remove the line below: funding agencies
% will be acknowledged with a custom tex file handled by EB chairs after Collab Round 2
% Version: 2026-06-17

The ALICE Collaboration would like to thank all its engineers and technicians for their invaluable contributions to the construction of the experiment and the CERN accelerator teams for the outstanding performance of the LHC complex.
The ALICE Collaboration gratefully acknowledges the resources and support provided by all Grid centres and the Worldwide LHC Computing Grid (WLCG) collaboration.
The ALICE Collaboration acknowledges the following funding agencies for their support in building and running the ALICE detector:
A. I. Alikhanyan National Science Laboratory (Yerevan Physics Institute) Foundation (ANSL), State Committee of Science and World Federation of Scientists (WFS), Armenia;
Austrian Academy of Sciences, Austrian Science Fund (FWF): [M 2467-N36] and Nationalstiftung f\"{u}r Forschung, Technologie und Entwicklung, Austria;
Ministry of Communications and High Technologies, National Nuclear Research Center, Azerbaijan;
Rede Nacional de Física de Altas Energias (Renafae), Financiadora de Estudos e Projetos (Finep), Funda\c{c}\~{a}o de Amparo \`{a} Pesquisa do Estado de S\~{a}o Paulo (FAPESP) and The Sao Paulo Research Foundation  (FAPESP), Brazil;
Bulgarian Ministry of Education and Science, within the National Roadmap for Research Infrastructures 2020-2027 (object CERN), Bulgaria;
Ministry of Education of China (MOEC) , Ministry of Science \& Technology of China (MSTC) and National Natural Science Foundation of China (NSFC), China;
Ministry of Science and Education and Croatian Science Foundation, Croatia;
Centro de Aplicaciones Tecnol\'{o}gicas y Desarrollo Nuclear (CEADEN), Cubaenerg\'{\i}a, Cuba;
Ministry of Education, Youth and Sports of the Czech Republic, Czech Republic;
The Danish Council for Independent Research | Natural Sciences, the VILLUM FONDEN and Danish National Research Foundation (DNRF), Denmark;
Helsinki Institute of Physics (HIP), Finland;
Commissariat \`{a} l'Energie Atomique (CEA) and Institut National de Physique Nucl\'{e}aire et de Physique des Particules (IN2P3) and Centre National de la Recherche Scientifique (CNRS), France;
Bundesministerium f\"{u}r Forschung, Technologie und Raumfahrt (BMFTR) and GSI Helmholtzzentrum f\"{u}r Schwerionenforschung GmbH, Germany;
National Research, Development and Innovation Office, Hungary;
Department of Atomic Energy Government of India (DAE), Department of Science and Technology, Government of India (DST), University Grants Commission, Government of India (UGC) and Council of Scientific and Industrial Research (CSIR), India;
National Research and Innovation Agency - BRIN, Indonesia;
Istituto Nazionale di Fisica Nucleare (INFN), Italy;
Japanese Ministry of Education, Culture, Sports, Science and Technology (MEXT) and Japan Society for the Promotion of Science (JSPS) KAKENHI, Japan;
Consejo Nacional de Ciencia (CONACYT) y Tecnolog\'{i}a, through Fondo de Cooperaci\'{o}n Internacional en Ciencia y Tecnolog\'{i}a (FONCICYT) and Direcci\'{o}n General de Asuntos del Personal Academico (DGAPA), Mexico;
Nederlandse Organisatie voor Wetenschappelijk Onderzoek (NWO), Netherlands;
The Research Council of Norway, Norway;
Pontificia Universidad Cat\'{o}lica del Per\'{u}, Peru;
Ministry of Science and Higher Education, National Science Centre and WUT ID-UB, Poland;
Korea Institute of Science and Technology Information and National Research Foundation of Korea (NRF), Republic of Korea;
Ministry of Education and Scientific Research, Institute of Atomic Physics, Ministry of Research and Innovation and Institute of Atomic Physics and Universitatea Nationala de Stiinta si Tehnologie Politehnica Bucuresti, Romania;
Ministerstvo skolstva, vyskumu, vyvoja a mladeze SR, Slovakia;
National Research Foundation of South Africa, South Africa;
Swedish Research Council (VR) and Knut \& Alice Wallenberg Foundation (KAW), Sweden;
European Organization for Nuclear Research, Switzerland;
Suranaree University of Technology (SUT), National Science and Technology Development Agency (NSTDA) and National Science, Research and Innovation Fund (NSRF via PMU-B B05F650021), Thailand;
Turkish Energy, Nuclear and Mineral Research Agency (TENMAK), Turkey;
National Academy of  Sciences of Ukraine, Ukraine;
Science and Technology Facilities Council (STFC), United Kingdom;
National Science Foundation of the United States of America (NSF) and United States Department of Energy, Office of Nuclear Physics (DOE NP), United States of America.
In addition, individual groups or members have received support from:
Czech Science Foundation (grant no. 23-07499S), Czech Republic;
FORTE project, reg.\ no.\ CZ.02.01.01/00/22\_008/0004632, Czech Republic, co-funded by the European Union, Czech Republic;
European Research Council (grant no. 101220549), European Union;
Deutsche Forschungs Gemeinschaft (DFG, German Research Foundation) ``Neutrinos and Dark Matter in Astro- and Particle Physics'' (grant no. SFB 1258), Germany;
CONVECS project, CUP C97H23001700002 FESR 2021-2027 program, Italy.

\end{acknowledgement}

% %%%%%%% Bibliography (In case of using bibtex generate the bbl requested by arXiv)
\bibliographystyle{utphys}   % Remember we use title in the biblio
\bibliography{references}

%%%%%%%%%%%%%%%%%%%%%%%%%%%%%%%%
% Appendices: yours (if any) + authorlist
%%%%%%%%%%%%%%%%%%%%%%%%%%%%%%%%
\newpage
\appendix

%
%\input{} % put your appendices here (if any)
%

%%%%% Authorlist - please do not touch: handled by EB chairs 
\section{The ALICE Collaboration}
\label{app:collab}
% ALICE Collaboration author list for 2026-06-17
\begin{flushleft} 
\small

D.A.H.~Abdallah\,\orcidlink{0000-0003-4768-2718}\,$^{\rm 134}$, 
I.J.~Abualrob\,\orcidlink{0009-0005-3519-5631}\,$^{\rm 112}$, 
S.~Acharya\,\orcidlink{0000-0002-9213-5329}\,$^{\rm 49}$, 
K.~Agarwal\,\orcidlink{0000-0001-5781-3393}\,$^{\rm II,}$$^{\rm 23}$, 
G.~Aglieri Rinella\,\orcidlink{0000-0002-9611-3696}\,$^{\rm 32}$, 
L.~Aglietta\,\orcidlink{0009-0003-0763-6802}\,$^{\rm 24}$, 
N.~Agrawal\,\orcidlink{0000-0003-0348-9836}\,$^{\rm 25}$, 
Z.~Ahammed\,\orcidlink{0000-0001-5241-7412}\,$^{\rm 132}$, 
S.~Ahmad\,\orcidlink{0000-0003-0497-5705}\,$^{\rm 15}$, 
Z.~Akbar$^{\rm 79}$
% ...

\section*{Affiliation Notes}

$^{\rm I}$ Deceased\\
$^{\rm II}$ Also at: INFN Trieste, Trieste, Italy\\
$^{\rm III}$ Also at: Fondazione Bruno Kessler (FBK), Trento, Italy\\
$^{\rm IV}$ Also at: Czech Technical University in Prague, Prague, Czech Republic\\
$^{\rm V}$ Also at: Dipartimento DET del Politecnico di Torino, Turin, Italy\\
$^{\rm VI}$ Also at: University College of Dublin, Dublin, Ireland\\
$^{\rm VII}$ Also at: Department of Applied Physics, Aligarh Muslim University, Aligarh, India\\
$^{\rm VIII}$ Also at: Institute of Theoretical Physics, University of Wroclaw, Wroclaw, Poland\\
$^{\rm IX}$ Also at: Facultad de Ciencias, Universidad Nacional Aut\'{o}noma de M\'{e}xico, Mexico City, Mexico\\

\section*{Collaboration Institutes}

$^{1}$ A.I. Alikhanyan National Science Laboratory (Yerevan Physics Institute) Foundation, Yerevan, Armenia\\
$^{2}$ AGH University of Krakow, Cracow, Poland\\
$^{3}$ Bogolyubov Institute for Theoretical Physics, National Academy of Sciences of Ukraine, Kyiv, Ukraine\\
$^{4}$ Bose Institute, Department of Physics  and Centre for Astroparticle Physics and Space Science (CAPSS), Kolkata, India\\
$^{5}$ California Polytechnic State University, San Luis Obispo, California, United States\\
$^{6}$ Central China Normal University, Wuhan, China\\
$^{7}$ Centro de Aplicaciones Tecnol\'{o}gicas y Desarrollo Nuclear (CEADEN), Havana, Cuba\\
$^{8}$ Centro de Investigaci\'{o}n y de Estudios Avanzados (CINVESTAV), Mexico City and M\'{e}rida, Mexico\\
$^{9}$ Chicago State University, Chicago, Illinois, United States\\
$^{10}$ China Nuclear Data Center, China Institute of Atomic Energy, Beijing, China\\
$^{11}$ China University of Geosciences, Wuhan, China\\
$^{12}$ Chungbuk National University, Cheongju, Republic of Korea\\
$^{13}$ Comenius University Bratislava, Faculty of Mathematics, Physics and Informatics, Bratislava, Slovak Republic\\
$^{14}$ Creighton University, Omaha, Nebraska, United States\\
$^{15}$ Department of Physics, Aligarh Muslim University, Aligarh, India\\
$^{16}$ Department of Physics, Pusan National University, Pusan, Republic of Korea\\
$^{17}$ Department of Physics, Sejong University, Seoul, Republic of Korea\\
$^{18}$ Department of Physics, University of California, Berkeley, California, United States\\
$^{19}$ Department of Physics, University of Oslo, Oslo, Norway\\
$^{20}$ Department of Physics and Technology, University of Bergen, Bergen, Norway\\
$^{21}$ Dipartimento di Fisica, Universit\`{a} di Pavia, Pavia, Italy\\
$^{22}$ Dipartimento di Fisica dell'Universit\`{a} and Sezione INFN, Cagliari, Italy\\
$^{23}$ Dipartimento di Fisica dell'Universit\`{a} and Sezione INFN, Trieste, Italy\\
$^{24}$ Dipartimento di Fisica dell'Universit\`{a} and Sezione INFN, Turin, Italy\\
$^{25}$ Dipartimento di Fisica e Astronomia dell'Universit\`{a} and Sezione INFN, Bologna, Italy\\
$^{26}$ Dipartimento di Fisica e Astronomia dell'Universit\`{a} and Sezione INFN, Catania, Italy\\
$^{27}$ Dipartimento di Fisica e Astronomia dell'Universit\`{a} and Sezione INFN, Padova, Italy\\
$^{28}$ Dipartimento di Fisica `E.R.~Caianiello' dell'Universit\`{a} and Gruppo Collegato INFN, Salerno, Italy\\
$^{29}$ Dipartimento DISAT del Politecnico and Sezione INFN, Turin, Italy\\
$^{30}$ Dipartimento di Scienze MIFT, Universit\`{a} di Messina, Messina, Italy\\
$^{31}$ Dipartimento Interateneo di Fisica `M.~Merlin' and Sezione INFN, Bari, Italy\\
$^{32}$ European Organization for Nuclear Research (CERN), Geneva, Switzerland\\
$^{33}$ Faculty of Electrical Engineering, Mechanical Engineering and Naval Architecture, University of Split, Split, Croatia\\
$^{34}$ Faculty of Nuclear Sciences and Physical Engineering, Czech Technical University in Prague, Prague, Czech Republic\\
$^{35}$ Faculty of Physics, Sofia University, Sofia, Bulgaria\\
$^{36}$ Faculty of Science, P.J.~\v{S}af\'{a}rik University, Ko\v{s}ice, Slovak Republic\\
$^{37}$ Faculty of Technology, Environmental and Social Sciences, Bergen, Norway\\
$^{38}$ Frankfurt Institute for Advanced Studies, Johann Wolfgang Goethe-Universit\"{a}t Frankfurt, Frankfurt, Germany\\
$^{39}$ Fudan University, Shanghai, China\\
$^{40}$ Gauhati University, Department of Physics, Guwahati, India\\
$^{41}$ Helmholtz-Institut f\"{u}r Strahlen- und Kernphysik, Rheinische Friedrich-Wilhelms-Universit\"{a}t Bonn, Bonn, Germany\\
$^{42}$ Helsinki Institute of Physics (HIP), Helsinki, Finland\\
$^{43}$ High Energy Physics Group,  Universidad Aut\'{o}noma de Puebla, Puebla, Mexico\\
$^{44}$ Horia Hulubei National Institute of Physics and Nuclear Engineering, Bucharest, Romania\\
$^{45}$ HUN-REN Wigner Research Centre for Physics, Budapest, Hungary\\
$^{46}$ Indian Institute of Technology Bombay (IIT), Mumbai, India\\
$^{47}$ Indian Institute of Technology Indore, Indore, India\\
$^{48}$ INFN, Laboratori Nazionali di Frascati, Frascati, Italy\\
$^{49}$ INFN, Sezione di Bari, Bari, Italy\\
$^{50}$ INFN, Sezione di Bologna, Bologna, Italy\\
$^{51}$ INFN, Sezione di Cagliari, Cagliari, Italy\\
$^{52}$ INFN, Sezione di Catania, Catania, Italy\\
$^{53}$ INFN, Sezione di Padova, Padova, Italy\\
$^{54}$ INFN, Sezione di Pavia, Pavia, Italy\\
$^{55}$ INFN, Sezione di Torino, Turin, Italy\\
$^{56}$ INFN, Sezione di Trieste, Trieste, Italy\\
$^{57}$ Inha University, Incheon, Republic of Korea\\
$^{58}$ Institute for Gravitational and Subatomic Physics (GRASP), Utrecht University/Nikhef, Utrecht, Netherlands\\
$^{59}$ Institute of Experimental Physics, Slovak Academy of Sciences, Ko\v{s}ice, Slovak Republic\\
$^{60}$ Institute of Physics, Homi Bhabha National Institute, Bhubaneswar, India\\
$^{61}$ Institute of Physics of the Czech Academy of Sciences, Prague, Czech Republic\\
$^{62}$ Institute of Space Science (ISS), Bucharest, Romania\\
$^{63}$ Institut f\"{u}r Kernphysik, Johann Wolfgang Goethe-Universit\"{a}t Frankfurt, Frankfurt, Germany\\
$^{64}$ Instituto de Ciencias Nucleares, Universidad Nacional Aut\'{o}noma de M\'{e}xico, Mexico City, Mexico\\
$^{65}$ Instituto de F\'{i}sica, Universidade Federal do Rio Grande do Sul (UFRGS), Porto Alegre, Brazil\\
$^{66}$ Instituto de F\'{\i}sica, Universidad Nacional Aut\'{o}noma de M\'{e}xico, Mexico City, Mexico\\
$^{67}$ iThemba LABS, National Research Foundation, Somerset West, South Africa\\
$^{68}$ Jeonbuk National University, Jeonju, Republic of Korea\\
$^{69}$ Korea Institute of Science and Technology Information, Daejeon, Republic of Korea\\
$^{70}$ Laboratoire de Physique Subatomique et de Cosmologie, Universit\'{e} Grenoble-Alpes, CNRS-IN2P3, Grenoble, France\\
$^{71}$ Lawrence Berkeley National Laboratory, Berkeley, California, United States\\
$^{72}$ Lund University Department of Physics, Division of Particle Physics, Lund, Sweden\\
$^{73}$ Marietta Blau Institute, Vienna, Austria\\
$^{74}$ Nagasaki Institute of Applied Science, Nagasaki, Japan\\
$^{75}$ Nara Women{'}s University (NWU), Nara, Japan\\
$^{76}$ National Centre for Nuclear Research, Warsaw, Poland\\
$^{77}$ National Institute of Science Education and Research, Homi Bhabha National Institute, Jatni, India\\
$^{78}$ National Nuclear Research Center, Baku, Azerbaijan\\
$^{79}$ National Research and Innovation Agency - BRIN, Jakarta, Indonesia\\
$^{80}$ Niels Bohr Institute, University of Copenhagen, Copenhagen, Denmark\\
$^{81}$ Nikhef, National institute for subatomic physics, Amsterdam, Netherlands\\
$^{82}$ Nuclear Physics Group, STFC Daresbury Laboratory, Daresbury, United Kingdom\\
$^{83}$ Nuclear Physics Institute of the Czech Academy of Sciences, Husinec-\v{R}e\v{z}, Czech Republic\\
$^{84}$ Oak Ridge National Laboratory, Oak Ridge, Tennessee, United States\\
$^{85}$ Ohio State University, Columbus, Ohio, United States\\
$^{86}$ Physics department, Faculty of science, University of Zagreb, Zagreb, Croatia\\
$^{87}$ Physics Department, Panjab University, Chandigarh, India\\
$^{88}$ Physics Department, University of Jammu, Jammu, India\\
$^{89}$ Physics Program and International Institute for Sustainability with Knotted Chiral Meta Matter (WPI-SKCM$^{2}$), Hiroshima University, Hiroshima, Japan\\
$^{90}$ Physikalisches Institut, Eberhard-Karls-Universit\"{a}t T\"{u}bingen, T\"{u}bingen, Germany\\
$^{91}$ Physikalisches Institut, Ruprecht-Karls-Universit\"{a}t Heidelberg, Heidelberg, Germany\\
$^{92}$ Physik Department, Technische Universit\"{a}t M\"{u}nchen, Munich, Germany\\
$^{93}$ Politecnico di Bari and Sezione INFN, Bari, Italy\\
$^{94}$ Research Division and ExtreMe Matter Institute EMMI, GSI Helmholtzzentrum f\"ur Schwerionenforschung GmbH, Darmstadt, Germany\\
$^{95}$ Saga University, Saga, Japan\\
$^{96}$ Saha Institute of Nuclear Physics, Homi Bhabha National Institute, Kolkata, India\\
$^{97}$ School of Physics and Astronomy, University of Birmingham, Birmingham, United Kingdom\\
$^{98}$ Secci\'{o}n F\'{\i}sica, Departamento de Ciencias, Pontificia Universidad Cat\'{o}lica del Per\'{u}, Lima, Peru\\
$^{99}$ SUBATECH, IMT Atlantique, Nantes Universit\'{e}, CNRS-IN2P3, Nantes, France\\
$^{100}$ Sungkyunkwan University, Suwon City, Republic of Korea\\
$^{101}$ Suranaree University of Technology, Nakhon Ratchasima, Thailand\\
$^{102}$ Technical University of Ko\v{s}ice, Ko\v{s}ice, Slovak Republic\\
$^{103}$ The Henryk Niewodniczanski Institute of Nuclear Physics, Polish Academy of Sciences, Cracow, Poland\\
$^{104}$ The University of Texas at Austin, Austin, Texas, United States\\
$^{105}$ Universidad Aut\'{o}noma de Sinaloa, Culiac\'{a}n, Mexico\\
$^{106}$ Universidade de S\~{a}o Paulo (USP), S\~{a}o Paulo, Brazil\\
$^{107}$ Universidade Estadual de Campinas (UNICAMP), Campinas, Brazil\\
$^{108}$ Universidade Federal do ABC, Santo Andre, Brazil\\
$^{109}$ Universitatea Nationala de Stiinta si Tehnologie Politehnica Bucuresti, Bucharest, Romania\\
$^{110}$ University of Cape Town, Cape Town, South Africa\\
$^{111}$ University of Derby, Derby, United Kingdom\\
$^{112}$ University of Houston, Houston, Texas, United States\\
$^{113}$ University of Jyv\"{a}skyl\"{a}, Jyv\"{a}skyl\"{a}, Finland\\
$^{114}$ University of Kansas, Lawrence, Kansas, United States\\
$^{115}$ University of Liverpool, Liverpool, United Kingdom\\
$^{116}$ University of Science and Technology of China, Hefei, China\\
$^{117}$ University of Silesia in Katowice, Katowice, Poland\\
$^{118}$ University of South-Eastern Norway, Kongsberg, Norway\\
$^{119}$ University of Tennessee, Knoxville, Tennessee, United States\\
$^{120}$ University of the Witwatersrand, Johannesburg, South Africa\\
$^{121}$ University of Tokyo, Tokyo, Japan\\
$^{122}$ University of Tsukuba, Tsukuba, Japan\\
$^{123}$ Universit\"{a}t M\"{u}nster, Institut f\"{u}r Kernphysik, M\"{u}nster, Germany\\
$^{124}$ Universit\'{e} Clermont Auvergne, CNRS/IN2P3, LPC, Clermont-Ferrand, France\\
$^{125}$ Universit\'{e} de Lyon, CNRS/IN2P3, Institut de Physique des 2 Infinis de Lyon, Lyon, France\\
$^{126}$ Universit\'{e} de Strasbourg, CNRS, IPHC UMR 7178, F-67000 Strasbourg, France, Strasbourg, France\\
$^{127}$ Universit\'{e} Paris-Saclay, Centre d'Etudes de Saclay (CEA), IRFU, D\'{e}partment de Physique Nucl\'{e}aire (DPhN), Saclay, France\\
$^{128}$ Universit\'{e}  Paris-Saclay, CNRS/IN2P3, IJCLab, Orsay, France\\
$^{129}$ Universit\`{a} degli Studi di Foggia, Foggia, Italy\\
$^{130}$ Universit\`{a} del Piemonte Orientale, Vercelli, Italy\\
$^{131}$ Universit\`{a} di Brescia, Brescia, Italy\\
$^{132}$ Variable Energy Cyclotron Centre, Homi Bhabha National Institute, Kolkata, India\\
$^{133}$ Warsaw University of Technology, Warsaw, Poland\\
$^{134}$ Wayne State University, Detroit, Michigan, United States\\
$^{135}$ Yale University, New Haven, Connecticut, United States\\
$^{136}$ Yildiz Technical University, Istanbul, Turkey\\
$^{137}$ Yonsei University, Seoul, Republic of Korea\\
$^{138}$ Affiliated with an institute formerly covered by a cooperation agreement with CERN\\
$^{139}$ Affiliated with an international laboratory covered by a cooperation agreement with CERN.\\

\end{flushleft} 

\end{document}